\documentclass{iopjournal}

\usepackage{amsmath,amssymb}
\usepackage{bm}
\usepackage{amsthm}
\usepackage{booktabs}
\usepackage{placeins}
\usepackage{mathtools}

\newtheorem{theorem}{Theorem}
\newtheorem{proposition}{Proposition}
\newtheorem{lemma}{Lemma}

\newcommand{\bs}{\bm{\sigma}}
\newcommand{\tr}{\mathrm{Tr}}
\providecommand{\vr}{}\renewcommand{\vr}{\mathbf{r}}
\newcommand{\vt}{\mathbf{t}}
\newcommand{\vn}{\mathbf{n}}
\newcommand{\vv}{\mathbf{v}}
\newcommand{\Inv}{\mathrm{Inv}}
\newcommand{\id}{\mathrm{id}}
\newcommand{\Ad}{\mathrm{Ad}}
\newcommand{\dnorm}[1]{\|#1\|_\diamond}
\newcommand{\lc}{\bm{\epsilon}}

\fancyhfoffset[L]{0mm}
\renewcommand{\articletype}[1]{}

\begin{document}

\articletype{Paper}

\title{Gate-free SU(2) twirling: rotating the classical input turns hardware noise in equivariant quantum circuits into depolarizing noise}

\author{Zeyu Yang$^{1,*}$ and Yu Xiao$^1$}

\affil{$^1$Department of Information and Communications Engineering, Aalto University, P.O. Box 15500, FI-00076 Aalto, Finland}

\affil{$^*$Author to whom any correspondence should be addressed.}

\email{zeyu.yang@aalto.fi}

\keywords{twirling, noise tailoring, quantum error mitigation, equivariant quantum circuits, geometric quantum machine learning, SU(2) symmetry}

\begin{abstract}
Equivariant quantum circuits for three-dimensional data are built to respect rotations, but hardware noise singles out laboratory axes and breaks this symmetry, so a model trained in one orientation fails in another. The standard Pauli twirl does not help, because it leaves dephasing untouched and its random gates cannot be moved through the non-Clifford data rotations of an encoding. We show that for SU(2)-equivariant circuits a twirl over the full rotation group needs no additional gate. It suffices to rotate the classical input by a fresh random rotation in every shot, and equivariance carries this one rotation to every noise location in the circuit. Arbitrary local noise between the gates, including coherent, non-unital and anisotropic errors, then acts on average like depolarizing noise with the same average gate fidelity, up to a second-order error that we bound and show to be nonzero in general. The resulting noise model has one parameter per location, which randomized benchmarking provides, and estimating the twirled output needs no extra shots. For noise at the end of the circuit the twirled output follows from the ideal one to all orders. Two- and three-body rotation invariants are then only rescaled and shifted by constants, and for identical unital noise the distortion of a degree-$k$ invariant is a scalar for every channel exactly when $k\in\{2,3,5\}$. On an IQM superconducting processor, the input twirl suppresses the first-order response to an injected coherent error by at least a factor of 4.9 at 95\% confidence, and the twirled outputs agree with a depolarizing prediction built from the device calibration alone. In simulations of rotation-invariant activity recognition from wearable inertial sensors with noise calibrated to IBM and IQM devices, the twirl restores the noiseless accuracy, also on dephasing-limited hardware where Pauli twirling recovers almost nothing.
\end{abstract}

\section{Introduction}\label{sec:intro}

Twirling is the standard way to give hardware noise a simple and predictable form. Averaging a noise channel over a group of unitaries, applied before the channel and undone after it, removes every part of the channel that is not symmetric under the group. Pauli twirling, or randomized compiling, inserts random Pauli gates around each gate and turns the noise into a Pauli channel~\cite{knill2005quantum,kern2005quantum,wallman2016noise,hashim2021randomized,cai2019constructing}. This turns coherent errors into incoherent ones and simplifies the noise models on which error mitigation relies~\cite{cai2023quantum}. Twirling over a unitary 2-design, or over all of SU(2) for one qubit, goes further and maps any channel to a depolarizing channel with the same average gate fidelity~\cite{bennett1996mixed,horodecki1999general,emerson2005scalable,dankert2009exact}. Both twirls need random gates around every noise location, and these gates must be commuted through the rest of the circuit. This is possible for Clifford gates but not for the continuous data rotations of the encoding circuits used in quantum machine learning~\cite{santos2024pseudo,tsubouchi2025symmetric}.

Such encodings are central to geometric quantum machine learning, which builds the symmetries of a task into the circuit~\cite{larocca2022group,meyer2023exploiting,nguyen2024theory,sauvage2024building}. For three-dimensional data, such as point clouds, molecular geometries, field measurements or the readings of a body-worn inertial sensor, the natural symmetry is rotation. The corresponding circuits are SU(2)-equivariant, with qubits carrying the data as spins~\cite{east2026spin,park2026hyqurp}, and they have been applied to molecular force fields~\cite{le2025symmetry,couzinie2025towards}. Rotating the input then rotates every qubit in the same way, and rotation-invariant observables give rotation-invariant predictions. Equivariant classifiers have also been built for discrete symmetries such as image rotations~\cite{sein2025image}, and most of these models have been evaluated only in noiseless simulation.

On hardware this symmetry is fragile. Amplitude damping, dephasing and asymmetric readout all single out laboratory axes, so the noisy circuit is no longer equivariant, and a classifier trained in one reference frame fails when the data arrive in another. T\"uys\"uz \emph{et al.}~\cite{tuysuz2024symmetry} observed this for a $\mathbb Z_2$ symmetry, showed that it grows with depth and noise strength, and asked whether twirling could make the noise symmetric again. Nguyen \emph{et al.}~\cite{nguyen2024theory} likewise named the symmetrization of noise as an open direction for equivariant models. Noise also affects trainability and symmetry in equivariant models more broadly~\cite{ugail2026coherence,punch2026balanced,larose2020robust,wang2021noise}. Pauli twirling does not solve the problem. A Pauli channel is rotation-symmetric only if it is depolarizing, so pure dephasing, the dominant error on many devices, is left exactly as it is, and the twirling gates do not pass through the data rotations.

\begin{figure}[t]
\centering
\includegraphics[width=0.62\textwidth]{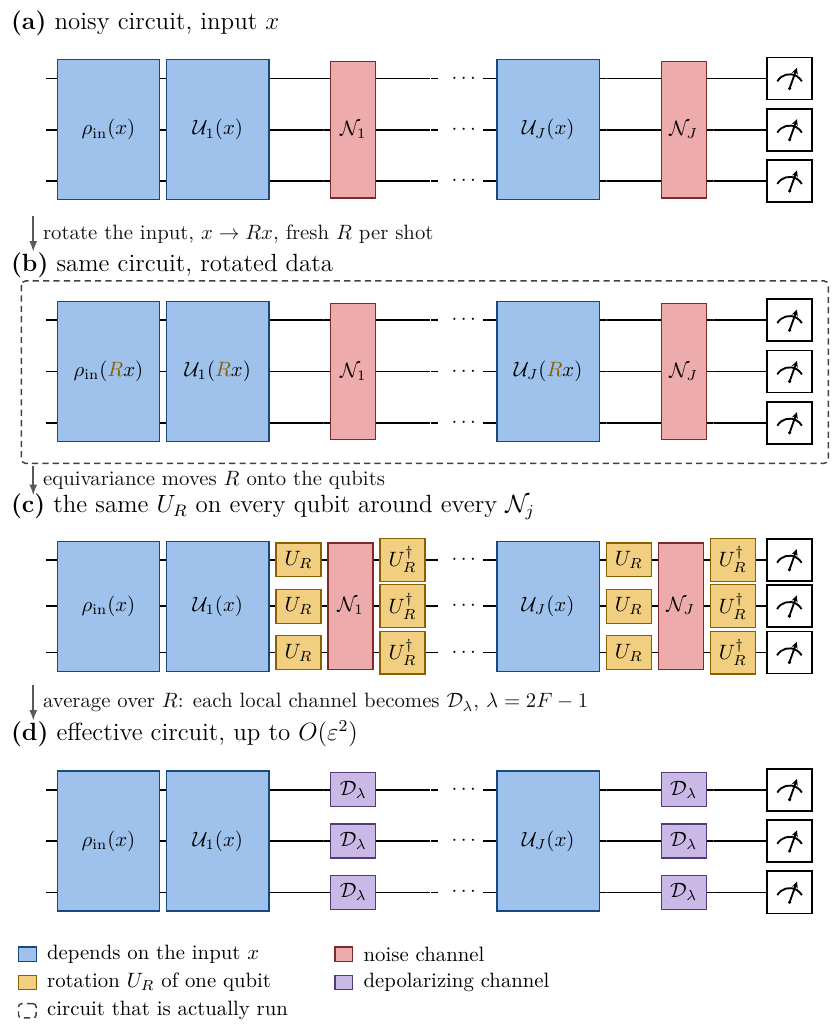}
\caption{The data-level twirl in four steps, drawn for three qubits. The key at the bottom gives the meaning of the colours and of the dashed frame. Blue boxes depend on the classical input, red boxes are noise channels, orange boxes are the rotation $U_R$ of a single qubit, and purple boxes are depolarizing channels. (a)~An SU(2)-equivariant circuit with a noise channel $\mathcal N_j$ after each layer. The $\mathcal N_j$ single out laboratory axes, so the output depends on the orientation of $x$. (b)~In every shot the classical input is rotated by a fresh random rotation $R$. The circuit and its gate count are unchanged. (c)~Every blue box is equivariant, Eq.~\eqref{eq:equiv}, so the rotation moves from the data into the circuit, Eq.~\eqref{eq:propagate}, and the same $U_R$ acts on every qubit before and after every noise channel. (d)~Averaging over $R$ replaces each local channel by the depolarizing channel $\mathcal D_\lambda$ with its own $\lambda=2F-1$ set by its average gate fidelity $F$. Theorem~\ref{thm:main} bounds the error of this replacement, and its proof follows the panels. The dashed frame marks the circuit that is actually run. Panels (c) and (d) are equivalent descriptions used in the proof, and no rotation gate is inserted.}\label{fig:overview}
\end{figure}

We propose to twirl the data instead of the qubits. The encoding and the circuit stay as they are, and the only change is that the classical input is rotated by a fresh random rotation $R$ before it is loaded in every shot. The input is classical, so this costs nothing. No gate is added, no parameter is tuned, and the variance per shot is that of an ordinary estimate. Equivariance turns this one classical rotation into the same rotation of every qubit at every noise location, and averaging over $R$ twirls every noise channel over SU(2). Figure~\ref{fig:overview} shows the whole argument. Theorem~\ref{thm:main} makes it quantitative. The input-twirled output equals the output of the same circuit with every local noise channel replaced by the depolarizing channel with the same average gate fidelity, up to an error of second order in the total noise strength, and Proposition~\ref{prop:tight} shows that this residual is generic. The twirled circuit is therefore described by one number per noise location, which randomized benchmarking reports, so its output can be predicted from calibration data and handed to mitigation methods that need a noise model. For noise at the end of the circuit, Theorems~\ref{thm:terminal} and~\ref{thm:degree} give the twirled output in closed form. Two- and three-body invariants are only rescaled and shifted by constants. For identical unital channels the distortion of a degree-$k$ invariant is a scalar for every channel exactly when $k\in\{2,3,5\}$. On two qubits of an IQM Garnet processor, the twirl removes the first-order effect of a coherent error placed between non-Clifford layers, and the remainder matches the depolarizing prediction from calibration data. In simulations of activity recognition from wearable sensors with noise calibrated to IBM and IQM devices, it restores the noiseless accuracy where the Pauli twirl does not.

The twirl itself is therefore not new. What is new is where it comes from. The group average is generated by the classical data and carried to every noise location by equivariance, so it needs no extra gates, and we give the resulting reduction to depolarizing noise with its error bound and its tightness. Related group averages appear in randomized measurements~\cite{elben2023toolbox,imai2024collective}, robust shadow estimation~\cite{chen2021robust}, symmetry verification and expansion~\cite{bonetmonroig2018low,mcardle2019error,cai2021symmetry,cai2023quantum}, group-theoretic mitigation~\cite{zhao2024group,tsubouchi2025symmetric,liao2025noise} and dynamical decoupling~\cite{zanardi1999symmetrizing,viola1999dynamical}. Closest in spirit, Lee and Choi~\cite{lee2026mitigating} apply symmetry transformations between Trotter layers and average the outcomes. There the transformations are gates inserted into a fixed circuit. Here they act on the classical input, form a continuous group and reach every noise location through equivariance. Frame averaging in classical machine learning~\cite{puny2022frame,duval2023faenet} and its quantum counterpart~\cite{dambruoso2026invariance} average over transformed inputs to make a model invariant. Here the same average acts on the hardware noise.

Section~\ref{sec:setting} defines the setting and the protocol. Section~\ref{sec:main} treats noise anywhere in the circuit and Sec.~\ref{sec:terminal} noise at its end. Section~\ref{sec:hw} reports the hardware test and Sec.~\ref{sec:app} the classification study. Section~\ref{sec:discussion} discusses the scope and the cost of the method, and Sec.~\ref{sec:conclusion} concludes. The proofs, the encodings and the details of all simulations and of the hardware run are given in the appendices.

\section{Setting}\label{sec:setting}

The input is a list of 3-vectors $x=(\vv_1,\dots,\vv_m)$ that all turn together when the reference frame turns, $Rx=(R\vv_1,\dots,R\vv_m)$ with $R\in\mathrm{SO}(3)$. Every rotation is implemented on a qubit by a unitary $U_R$ that rotates the Bloch sphere, $U_R(\vn\cdot\bs)U_R^\dagger=(R\vn)\cdot\bs$ for every unit vector $\vn$, with $\bs=(X,Y,Z)$. On $n$ qubits we write $\Ad_R(W)=U_R^{\otimes n}WU_R^{\dagger\otimes n}$ for any operator $W$. A state preparation $x\mapsto\rho_{\rm in}(x)$ is covariant, and a data-dependent operation $\mathcal U(x)$ is equivariant, if rotating the data is the same as rotating the qubits,
\begin{equation}\label{eq:equiv}
\rho_{\rm in}(Rx)=\Ad_R\,\rho_{\rm in}(x),\qquad \mathcal U(Rx)=\Ad_R\,\mathcal U(x)\,\Ad_R^{-1}.
\end{equation}
The simplest covariant state puts each vector on one qubit with Bloch vector $\vv/|\vv|$. Data rotations $e^{-ig\hat\vv\cdot\bs/2}$, which turn a qubit by an angle $g$ about the direction $\hat\vv$ of an input vector, and exchange gates $e^{-ia\,\bs_i\cdot\bs_j}$ with angle $a$ on qubits $i$ and $j$ are equivariant, and so is any circuit built from them. Appendix~\ref{app:enc} gives the encodings used below. An observable $O$ is invariant if $\Ad_R(O)=O$, for example $\bs_i\cdot\bs_j=X_iX_j+Y_iY_j+Z_iZ_j$, where $\bs_i=(X_i,Y_i,Z_i)$ collects the Pauli operators on qubit $i$.

An ideal circuit applies equivariant layers $\mathcal U_1(x),\dots,\mathcal U_J(x)$ to $\rho_{\rm in}(x)$, with maps acting from right to left. Its output $f(x)=\tr[O\,\mathcal U_J(x)\cdots\mathcal U_1(x)\,\rho_{\rm in}(x)]$ is rotation invariant, because by Eq.~\eqref{eq:equiv} the rotation can be moved onto $O$, where it acts trivially. On hardware a channel $\mathcal N_j$ follows each layer, as in Fig.~\ref{fig:overview}(a), and the noisy output
\begin{equation}\label{eq:noisy}
\tilde f(x)=\tr\big[O\;\mathcal N_J\,\mathcal U_J(x)\cdots\mathcal N_1\,\mathcal U_1(x)\;\rho_{\rm in}(x)\big]
\end{equation}
is no longer invariant. The $\mathcal N_j$ are arbitrary channels that do not depend on $x$, and readout noise is the last of them. The data-twirled output is the noisy output averaged over all orientations of the input,
\begin{equation}\label{eq:ftw}
f_{\rm tw}(x)=\int dR\;\tilde f(Rx),
\end{equation}
where $dR$ is the normalised Haar measure on SO(3). It is estimated from $S$ shots by loading a fresh rotated input $R_sx$ in every shot $s=1,\dots,S$ and averaging the measured outcomes. For an observable with eigenvalues $y_s=\pm1$, since the conditional mean is $\mathbb E[y_s\,|\,R_s]=\tilde f(R_sx)$, the estimate is unbiased and has the variance $(1-f_{\rm tw}^2)/S$ of an ordinary $S$-shot estimate. In practice the protocol has three steps. First, the encoding and the circuit are left unchanged. Second, in every shot $s$ a rotation $R_s$ is drawn at random and the input $R_sx$ is loaded instead of $x$. Third, the outcomes of all shots are averaged as usual. No gate is added and no parameter is tuned, as Fig.~\ref{fig:overview}(b) shows. The twirled output is rotation invariant by construction. The question is how it is related to $f$.

For one qubit the answer is standard. A qubit channel maps the state $\tfrac12(I+\vr\cdot\bs)$ with Bloch vector $\vr$ to the state with Bloch vector $A\vr+\vt$, where $A$ is a real $3\times3$ matrix and $\vt$ a shift vector. For example, dephasing of strength $p$ multiplies the $x$ and $y$ components of $\vr$ by $1-2p$. Its SU(2) twirl, the average of $V^\dagger\mathcal N(V\rho V^\dagger)V$ over Haar-random single-qubit unitaries $V$, is the depolarizing channel~\cite{emerson2005scalable,dankert2009exact,nielsen2002simple}
\begin{equation}\label{eq:su2}
\mathcal D_\lambda:\ \vr\mapsto\lambda\vr,\qquad \lambda=\tfrac13\tr(A)=2F-1,
\end{equation}
where $F$ is the average gate fidelity measured by randomized benchmarking~\cite{magesan2011scalable}. The Pauli twirl, the same average over the Pauli operators $V\in\{I,X,Y,Z\}$, instead keeps only the diagonal of $A$ and sets $\vt=0$~\cite{wallman2016noise}, so it removes shifts such as readout bias but not anisotropy, and dephasing is a fixed point. The rest of the paper extends Eq.~\eqref{eq:su2} from one channel to a whole circuit.

\section{Noise anywhere in the circuit}\label{sec:main}

The input rotation reaches every noise location. Inserting Eq.~\eqref{eq:equiv} into Eq.~\eqref{eq:noisy} at $Rx$ and writing each $\mathcal N_j\Ad_R=\Ad_R\mathcal N_j^R$ with the rotated channel
\begin{equation}\label{eq:NR}
\mathcal N_j^R=\Ad_R^{-1}\,\mathcal N_j\,\Ad_R
\end{equation}
moves all rotations to the left, where the invariance of $O$ removes them. The result is
\begin{equation}\label{eq:propagate}
\tilde f(Rx)=\tr\big[O\;\mathcal N_J^R\,\mathcal U_J(x)\cdots\mathcal N_1^R\,\mathcal U_1(x)\;\rho_{\rm in}(x)\big],
\end{equation}
which is the circuit of Fig.~\ref{fig:overview}(c). Averaging over $R$ twirls each channel. The only subtlety is that all channels share the same $R$, so products of several of them are twirled jointly rather than factor by factor. These products are of second order, which gives our main result. In it, $\id$ is the identity channel and $\|O\|_\infty$ is the largest absolute eigenvalue of $O$. For an operator $W$ the trace norm is $\|W\|_1=\tr\sqrt{W^\dagger W}$, and for a linear map $\Phi$ the diamond norm is $\dnorm{\Phi}=\max_\rho\|(\Phi\otimes\id)(\rho)\|_1$, with the maximum over states $\rho$ of the system and an ancilla of equal size~\cite{watrous2018theory}. The quantity $\dnorm{\mathcal N-\id}$ is the worst-case error of a channel.

\begin{theorem}[Input twirling makes noise depolarizing]\label{thm:main}
Let every noise channel be local, $\mathcal N_j=\bigotimes_q\mathcal N_{j,q}$, where $\mathcal N_{j,q}$ acts on qubit $q$ with average gate fidelity $F_{j,q}$. Let $f_{\rm dep}(x)$ be the output of the same circuit with every $\mathcal N_{j,q}$ replaced by $\mathcal D_{\lambda_{j,q}}$ with $\lambda_{j,q}=2F_{j,q}-1$. Then
\begin{equation}\label{eq:bound}
\big|f_{\rm tw}(x)-f_{\rm dep}(x)\big|\;\le\;2\|O\|_\infty\big(e^{\varepsilon}-1-\varepsilon\big),
\end{equation}
where $\varepsilon=\sum_{j,q}\dnorm{\mathcal N_{j,q}-\id}$ is the total noise strength.
\end{theorem}

The right-hand side equals $\|O\|_\infty\varepsilon^2+O(\varepsilon^3)$.

\begin{proof}
Each local channel $\mathcal N_{j,q}$ can be written as its own layer, separated from the others by identity layers, which are equivariant. We may therefore take every $\mathcal N_j$ to act on one qubit and drop the index $q$. Let $\varepsilon_j=\dnorm{\mathcal N_j-\id}$. To compare circuits that differ only in what sits at the noise locations, we write the output as a function of these maps. For linear maps $\mathcal M_1,\dots,\mathcal M_J$ placed at the $J$ noise locations, the circuit outputs
\begin{equation*}
h(\mathcal M_1,\dots,\mathcal M_J)=\tr\big[O\,\mathcal M_J\,\mathcal U_J(x)\cdots\mathcal M_1\,\mathcal U_1(x)\,\rho_{\rm in}(x)\big].
\end{equation*}
This function is linear in each argument, and the outputs we need are its values. The noisy output is $\tilde f(x)=h(\mathcal N_1,\dots,\mathcal N_J)$, and by Eq.~\eqref{eq:propagate} the twirled output is $f_{\rm tw}=\int dR\,h(\mathcal N_1^R,\dots,\mathcal N_J^R)$. For a single-qubit channel, $\Ad_R$ acts on the other qubits as the identity, and Eqs.~\eqref{eq:NR} and~\eqref{eq:su2} give $\int dR\,\mathcal N_j^R=\mathcal D_{\lambda_j}$, so $f_{\rm dep}=h(\int dR\,\mathcal N_1^R,\dots,\int dR\,\mathcal N_J^R)$.

Write $\mathcal N_j^R=\id+\Delta_j^R$ and $\int dR\,\mathcal N_j^R=\id+\overline\Delta_j$. Multilinearity expands $h$ into a sum over the sets $\mathcal T\subseteq\{1,\dots,J\}$ of locations that carry a $\Delta$,
\begin{equation*}
h(\id+\Delta_1,\dots,\id+\Delta_J)=\sum_{\mathcal T}h_{\mathcal T}(\Delta),
\end{equation*}
where $h_{\mathcal T}$ has $\Delta_j$ in the slots $j\in\mathcal T$ and $\id$ elsewhere. The term with $\mathcal T=\emptyset$ is the same in $f_{\rm tw}$ and $f_{\rm dep}$. A term with $\mathcal T=\{j\}$ is linear in its single $\Delta_j^R$, so its average over $R$ is the same term evaluated at $\overline\Delta_j$. These terms cancel in the difference, and
\begin{align}
\big|f_{\rm tw}-f_{\rm dep}\big|
&=\Big|\sum_{|\mathcal T|\ge2}\Big[\int\!dR\;h_{\mathcal T}(\Delta^R)-h_{\mathcal T}(\overline\Delta)\Big]\Big|\nonumber\\
&\le\sum_{|\mathcal T|\ge2}\Big[\int\!dR\;\big|h_{\mathcal T}(\Delta^R)\big|+\big|h_{\mathcal T}(\overline\Delta)\big|\Big]\nonumber\\
&\le2\|O\|_\infty\sum_{|\mathcal T|\ge2}\;\prod_{j\in\mathcal T}\varepsilon_j\nonumber\\
&=2\|O\|_\infty\Big[\prod_j(1+\varepsilon_j)-1-\sum_j\varepsilon_j\Big]\nonumber\\
&\le2\|O\|_\infty\big(e^{\varepsilon}-1-\varepsilon\big).\label{eq:proof}
\end{align}
The first inequality is the triangle inequality. The second uses $|\tr(OW)|\le\|O\|_\infty\|W\|_1$, the submultiplicativity of the diamond norm, $\dnorm{\mathcal U}=1$ for channels, and $\dnorm{\Delta_j^R}=\varepsilon_j$ and $\dnorm{\overline\Delta_j}\le\varepsilon_j$, which follow from the unitary invariance of the diamond norm and the convexity of norms. The equality holds because $\prod_j(1+\varepsilon_j)$ is the sum over all $\mathcal T$, from which the empty set and the single locations are removed. The last line uses $1+\varepsilon_j\le e^{\varepsilon_j}$.
\end{proof}

The theorem says that everything about a noise channel except its fidelity cancels at first order. The coherent part, the shift $\vt$ and the anisotropy of every channel drop out at every depth, and only one parameter per location remains, which randomized benchmarking measures. The hardware test in Sec.~\ref{sec:hw} shows that this one-parameter model predicts the twirled output without any fit. The proof uses only Eq.~\eqref{eq:equiv}, so it holds for any covariant encoding. For correlated noise the same bound holds when $f_{\rm dep}$ uses the collective twirl $\int dR\,\mathcal N_j^R$ of each channel, which commutes with every $\Ad_R$, and the proof is unchanged. The proof also uses only first moments over rotations, through Eq.~\eqref{eq:su2}, which matters for the hardware test below. The second-order residual cannot be removed by a single shared rotation.

\begin{proposition}[The residual is generic]\label{prop:tight}
Prepare two qubits in a product state with Bloch vectors $\vr_1$ and $\vr_2$, apply dephasing of strength $p$ twice to qubit~1 with no gate in between, and measure $O=\bs_1\cdot\bs_2$. Then $f_{\rm tw}-f_{\rm dep}=\tfrac89\,p^2\;\vr_1\cdot\vr_2$.
\end{proposition}

The two dephasing channels see the same $R$ and compose into one stronger channel before they are twirled, whereas $f_{\rm dep}$ depolarizes them one by one. The two-line calculation is in appendix~\ref{app:props}. Removing this residual would require an independent random frame at every location, which means inserted gates, as in randomized compiling for Clifford circuits.

\begin{figure}[t]
\centering
\includegraphics[width=0.6\textwidth]{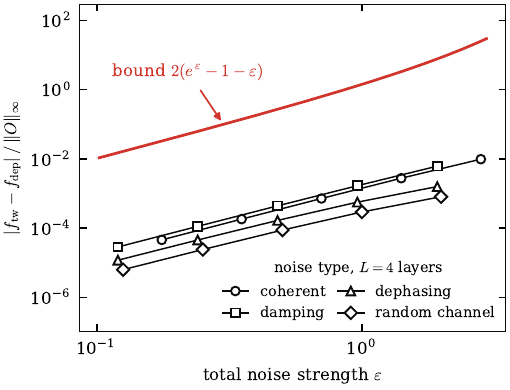}
\caption{Numerical check of Theorem~\ref{thm:main} on three qubits with four layers of exchange gates and data rotations and noise after every layer on every qubit. Symbols show the distance of the twirled output from the depolarizing prediction, divided by $\|O\|_\infty$ and averaged over three inputs and three invariant observables, for four noise types. The red line is the bound $2(e^\varepsilon-1-\varepsilon)$ of Eq.~\eqref{eq:bound}. Both axes are logarithmic, so a power law $\varepsilon^\alpha$ appears as a straight line of slope $\alpha$. Haar integrals and diamond norms are exact.}\label{fig:deep}
\end{figure}

Figure~\ref{fig:deep} compares the twirled residual with the bound for four layers, and one to three layers give the same picture. For one to four layers the residual grows as $\varepsilon^\alpha$ with fitted exponents $\alpha$ between 1.77 and 2.00, the same order as the bound. On average over inputs and observables it lies between $10^{-4}$ and $6.3\times10^{-3}$ of the bound, and for every single input and observable below $1.1\times10^{-2}$. The bound is a worst case over all channels and observables, so its constant is loose by two to four orders of magnitude, while its order is attained. Without the twirl the output deviates from $f_{\rm dep}$ already at first order, with fitted exponents between 0.79 and 0.99 at three layers.

Theorem~\ref{thm:main} assumes that the noise does not depend on the input. In an encoding circuit the data set the gate angles, so this is not automatic. If the noise depends on the input, $\mathcal N_j=\mathcal N_j(x)$, choose input-independent channels $\mathcal M_j$ and let $\delta_j=\sup_R\dnorm{\mathcal N_j(Rx)-\mathcal M_j}$.

\begin{proposition}[Input-dependent noise]\label{prop:inputdep}
With $f^{\mathcal M}_{\rm dep}$ and $\varepsilon$ defined as in Theorem~\ref{thm:main} for the channels $\mathcal M_j$,
\begin{equation}\label{eq:inputdep}
\big|f_{\rm tw}(x)-f^{\mathcal M}_{\rm dep}(x)\big|\le\|O\|_\infty\sum_j\delta_j+2\|O\|_\infty\big(e^{\varepsilon}-1-\varepsilon\big).
\end{equation}
Noise that keeps a layer equivariant can be counted as part of that layer and does not enter $\delta_j$.
\end{proposition}

The proof, given in appendix~\ref{app:props}, replaces $\mathcal N_j(Rx)$ by $\mathcal M_j$ one location at a time, bounds each step by $\|O\|_\infty\delta_j$, and applies Theorem~\ref{thm:main} to the $\mathcal M_j$. Only the variation of the noise with the input survives, at first order. An over-rotation of every data gate by a fixed factor $1+\kappa$ with a small $\kappa$, $e^{-i(1+\kappa)g\hat\vv\cdot\bs/2}$, is still equivariant and does not break the symmetry at all. What does break it is an error tied to the laboratory frame whose strength depends on the rotated input. In simulations on three qubits, a coherent error after each data rotation whose angle is proportional to $\kappa$ and independent of the input gives a residual $\propto\kappa^{2.00}$, the same error with an angle that depends on the rotated input gives $\propto\kappa^{1.02}$, and the over-rotation leaves the output exactly invariant, as detailed in appendix~\ref{app:props}.

\section{Noise at the end of the circuit}\label{sec:terminal}

When the noise acts after the last data-dependent gate, as readout and idle noise do, there is nothing for the rotation to pass through, and the twirled output is an explicit function of the ideal one to all orders. Let local channels with Bloch representation $(A_l,\vt_l)$, as in Sec.~\ref{sec:setting}, act on the qubits $l$ of a covariant state $\rho(x)$, which may be entangled, and write $\langle\cdot\rangle_x$ and $\langle\cdot\rangle^{\rm noisy}_x$ for the expectation values before and after the channels.

\begin{theorem}[Two- and three-body invariants]\label{thm:terminal}
For any channels on qubits $i$ and $j$,
\begin{equation}\label{eq:two}
\int\!dR\;\langle\bs_i\cdot\bs_j\rangle^{\rm noisy}_{Rx}=c_{ij}\,\langle\bs_i\cdot\bs_j\rangle_x+\vt_i\cdot\vt_j,
\end{equation}
with $c_{ij}=\frac13\tr(A_i^{\!\top}A_j)$. For channels on qubits $i$, $j$ and $l$ that are identical or unital,
\begin{equation}\label{eq:three}
\int\!dR\;\langle\bs_i\cdot(\bs_j\times\bs_l)\rangle^{\rm noisy}_{Rx}=d_{ijl}\,\langle\bs_i\cdot(\bs_j\times\bs_l)\rangle_x,
\end{equation}
where $d_{ijl}$ is the mixed determinant of $A_i$, $A_j$ and $A_l$, Eq.~\eqref{eq:dmixed}. For identical channels with matrix $A$, $d_{ijl}=|A|$ is its determinant.
\end{theorem}

The coefficients do not depend on the input. Every twirled two- or three-body feature is therefore an affine function of the ideal one with the same constants for all data, and per-feature standardisation recovers the ideal feature exactly up to sign without a noise model.

A degree-$k$ invariant contracts the correlation tensor of $k$ qubits $l_1,\dots,l_k$,
\[
T_{a_1\dots a_k}=\langle\sigma^{a_1}_{l_1}\cdots\sigma^{a_k}_{l_k}\rangle_x,
\]
with a rotation-invariant tensor $C$, where $\sigma^a_l$ with $a=1,2,3$ is $X$, $Y$ or $Z$ on qubit $l$. These tensors form the space
\[
\Inv_k=\big\{C\in(\mathbb R^3)^{\otimes k}\;:\;R^{\otimes k}C=C,\ \ \forall R\in{\rm SO}(3)\big\},
\]
where $R^{\otimes k}$ applies $R$ to every index of $C$. It is spanned by products of Kronecker deltas $\delta$, times one Levi-Civita tensor $\lc$ for odd $k$~\cite{weyl1946classical}, and we use the inner product $\langle C,C'\rangle=\sum_{\mathbf a}C_{\mathbf a}C'_{\mathbf a}$ on such tensors, where the sum runs over all index tuples $\mathbf a=(a_1,\dots,a_k)$. For identical unital channels, $A_l=A$ and $\vt_l=0$ on every qubit, the twirled degree-$k$ features follow from the ideal ones by the linear map
\begin{equation}\label{eq:Phi}
\Phi_k=P_k\,(A^{\!\top})^{\otimes k}\big|_{\Inv_k},\qquad P_k=\int dR\;R^{\otimes k},
\end{equation}
where $P_k$ is the orthogonal projector onto $\Inv_k$, see appendix~\ref{app:aux}, and $|_{\Inv_k}$ denotes the restriction to $\Inv_k$.

\begin{theorem}[Structure of the degree-$k$ distortion]\label{thm:degree}
Let $s_{\min}$ and $s_{\max}$ be the smallest and largest singular values of $A$, $|A|$ its determinant, and $c=\frac13\tr(A^{\!\top}A)$. Every eigenvalue $\mu$ of $\Phi_k$ has the sign of $|A|^k$ and satisfies
\begin{equation}\label{eq:spec}
s_{\min}^k\;\le\;|\mu|\;\le\;s_{\max}^k ,
\end{equation}
so $\Phi_k$ is invertible whenever $|A|\neq0$. Moreover, $\Phi_k$ is a multiple of the identity for every channel if and only if $k\in\{2,3,5\}$, with
\begin{equation}\label{eq:dich}
\Phi_2=c,\qquad\Phi_3=|A|,\qquad\Phi_5=c\,|A| .
\end{equation}
For $k=4$ and $k\ge6$ this holds only if $A^{\!\top}A\propto I$.
\end{theorem}

\begin{figure}[t]
\centering
\includegraphics[width=0.6\textwidth]{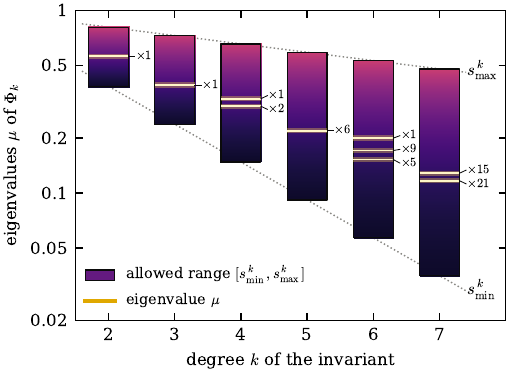}
\caption{Spectrum of the degree-$k$ distortion $\Phi_k$ of Eq.~\eqref{eq:Phi} for one anisotropic unital channel, a Pauli channel with diagonal $(0.90,0.70,0.62)$ between two random rotations. Each strip spans the range $[s_{\min}^k,s_{\max}^k]$ allowed by Eq.~\eqref{eq:spec}. The bright lines inside it are the eigenvalues, and the labels give their multiplicities, which add up to the dimension 1, 1, 3, 6, 15 and 36 of $\Inv_k$. For $k=2$, 3 and 5 all eigenvalues coincide, at $c=0.561$, $|A|=0.391$ and $c\,|A|=0.219$, so $\Phi_k$ is a scalar. For $k=4$, 6 and 7 the spectrum splits. The large multiplicities reflect the invariance of $\Phi_k$ under permutations of the $k$ qubits. The vertical axis is logarithmic, and the dotted curves connect the bounds.}\label{fig:thm3}
\end{figure}

Figure~\ref{fig:thm3} shows both statements for one channel. The spectral bound says that the twirl loses no information, and it limits the cost of undoing the distortion, because the variance of the corrected degree-$k$ estimate grows by at most $s_{\min}^{-2k}$. The bound is a worst case. Equality holds only for isotropic channels, $A^{\!\top}A\propto I$, where the two ends coincide. For an anisotropic channel every eigenvalue lies strictly inside, because an invariant tensor cannot concentrate on the direction of a single singular value, and in Fig.~\ref{fig:thm3} the eigenvalues stay a factor between about 1.4 and 4 away from either end. Sharper bounds for a given channel are left open. The dichotomy explains why two- and three-body features are special. At $k=4$, anisotropic noise reweights the irreducible components of a feature at second order in the anisotropy, and standardisation cannot undo this. Both theorems are proved in appendices~\ref{app:two} and~\ref{app:degree}, and appendix~\ref{app:general} gives the general form for arbitrary local channels. On a synthetic six-class task with dephasing, damping, coherent detuning and asymmetric readout at the end of the encoding, the twirl holds the noiseless accuracy for two-body features under every channel, while four-body features lose up to 3.3 percentage points (pp) under strong dephasing, the non-scalar case $k=4$, as Fig.~\ref{fig:synth} in appendix~\ref{app:general} shows.

\section{Hardware demonstration}\label{sec:hw}

\begin{figure}[t]
\centering
\includegraphics[width=0.75\textwidth]{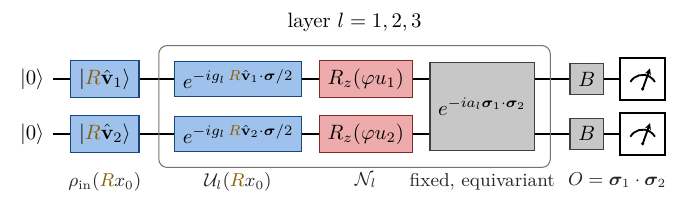}
\caption{Hardware circuit. This is the circuit of Fig.~\ref{fig:overview}(b) for two qubits, with the same colours. Blue boxes depend on the input $Rx_0$, rotated by the same $R$ in every box, namely the preparation of each qubit in the Bloch direction $R\hat{\mathbf v}_q$ of one rotated input vector and the non-Clifford data rotations with $g=(1.1,0.8,1.3)$. Red boxes are the injected coherent error $R_z(\varphi u_q)$ with $u=(1,-0.6)$ and $\varphi\in\{0,\pm0.6\}$\,rad, which plays the role of $\mathcal N_l$. Grey boxes are fixed gates that do not depend on the input. The exchange gate with $a=(0.45,0.8,0.3)$ is equivariant and joins the data rotation of the next layer to form $\mathcal U_{l+1}$, and the last one commutes with $O$. The gate $B$ changes the basis for measuring $O=\bs_1\cdot\bs_2$. The input twirl changes only the blue boxes and adds no gate. A Pauli twirl would need random Pauli gates on both sides of every red box, which cannot be merged into the non-Clifford blue rotations, and it would leave dephasing along $z$, which still breaks the rotation symmetry.}\label{fig:hwdesign}
\end{figure}

We tested Theorem~\ref{thm:main} on two physically coupled qubits of an IQM Garnet superconducting processor. The circuit of Fig.~\ref{fig:hwdesign} applies three layers of data rotations, an injected coherent error and an exchange gate to an input $x_0$ of two unit vectors. The injected error on qubit $q$ is the rotation $R_z(\varphi u_q)=e^{-i\varphi u_qZ/2}$ about the $z$ axis, with a common angle $\varphi$ in radians and fixed weights $u_q$. The injected error plays the role of $\mathcal N_j$. It is not equivariant, it sits between non-Clifford layers, and its sign can be flipped at will, so its first-order effect can be isolated cleanly. The native noise of the device is tested separately, through a fit-free prediction.

The first-order statement needs no Haar-random rotations. The proof of Theorem~\ref{thm:main} uses only the averages $\int dR\,R^{\top}AR=\frac13\tr(A)\,I$ and $\int dR\,R^\top\vt=0$, and both hold exactly for the uniform average over the 24 rotations that map a regular octahedron onto itself, by Lemma~\ref{lem:haar}. We therefore run the 24 rotated inputs shown in Fig.~\ref{fig:octa} of appendix~\ref{app:hw}. Higher orders differ slightly from the Haar average, and we include this design error, 0.012 by simulation, in all standard errors.

Writing $\tilde f_\varphi$ and $f_{{\rm tw},\varphi}$ for the outputs at injected angle $\varphi$, the difference
\begin{equation}\label{eq:dR}
d_R=\tilde f_{+\varphi}(Rx_0)-\tilde f_{-\varphi}(Rx_0)
\end{equation}
contains only odd orders in $\varphi$. Theorem~\ref{thm:main} predicts that $d_R$ is large for individual $R$ but averages to zero. We also predict $f_{\rm tw}$ without fitting, by replacing every gate with a depolarizing channel of the fidelity reported by the device at run time, the injected error with $\lambda=(1+2\cos\varphi u_q)/3$ from Eq.~\eqref{eq:su2}, and readout with the confusion matrix measured in the same session. The experiment comprises 24 rotations, 3 values of $\varphi$, 3 bases and 200 shots per circuit, which together with readout calibration amounts to 47\,200 shots.

\begin{figure}[t]
\centering
\includegraphics[width=0.6\textwidth]{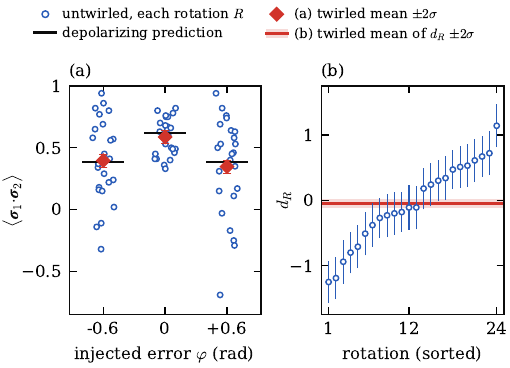}
\caption{Hardware results on IQM Garnet with 200 shots per circuit and basis. (a)~Open circles are the outputs for the 24 rotated inputs at each injected angle $\varphi$. Red diamonds are their mean, which is the twirled output, with two standard errors, and black bars are the fit-free depolarizing prediction. (b)~Open circles are the first-order part $d_R$ of Eq.~\eqref{eq:dR} at $\varphi=0.6$\,rad for each rotation, sorted, with two standard errors. The red line is the twirled mean of $d_R$, and the shaded band its two standard errors.}\label{fig:hw}
\end{figure}

Figure~\ref{fig:hw} shows the results. Without the twirl the output depends strongly on orientation. Against the depolarizing prediction, which is the same for every $R$, the 24 untwirled outputs give $\chi^2$ values of 206, 42 and 292 for 24 degrees of freedom at $\varphi=-0.6$, $0$ and $+0.6$, with $p$ values of $8\times10^{-31}$, $0.013$ and $7\times10^{-48}$. Even at $\varphi=0$ the device's own errors break the symmetry. With the twirl, the first-order response vanishes. The part $d_R$ has a root-mean-square value of 0.60 over rotations, but its average is $-0.049\pm0.037$, compatible with zero, which is a suppression by at least a factor of 4.9 at 95\% confidence. What remains is the predicted depolarizing loss. The even part $\frac12(f_{{\rm tw},+\varphi}+f_{{\rm tw},-\varphi})-f_{{\rm tw},0}$ is $-0.215\pm0.032$, against $-0.231$ predicted, and the twirled outputs 0.396, 0.587 and 0.347, each with a standard error of 0.026, agree with the predictions 0.385, 0.616 and 0.385 within 1.5 standard errors.

The compiler merges the two-qubit circuit into one unitary per input, so the native noise acts at the locations of the compiled circuit and not between the logical layers. For the injected error, which belongs to the logical circuit, the test is exact. For the native noise it tests the weaker statement that the twirled output is described by depolarizing channels with the calibrated fidelities. Device and analysis details are given in appendix~\ref{app:hw}.

\section{Rotation-invariant classification}\label{sec:app}

\begin{table}[t]
\caption{Leave-one-subject-out accuracy with Haar-rotated test sensors under noise calibrated to IBM Kingston and IQM Garnet as described in the text, with all error rates scaled by 1, 4 and 8 and exact expectations. Each cell lists the accuracy without mitigation, with the Pauli twirl and with the SU(2) twirl. The noiseless accuracies for the test rotations used here are 0.892 for E1 and 0.901 for E2 on StrengthSense, and 0.828 and 0.812 on UCI-HAR. The SU(2) column equals the noiseless accuracy because by Theorem~\ref{thm:terminal} the twirled E1 features are affine functions of the ideal ones and standardisation removes the constants. For the four-body E2 features the residual distortion of Theorem~\ref{thm:degree} changes the accuracy by less than 0.001.}\label{tab:device}
\centering\setlength{\tabcolsep}{4pt}
\begin{tabular}{llcccc}
\toprule
 & & \multicolumn{2}{c}{StrengthSense} & \multicolumn{2}{c}{UCI-HAR}\\ \cmidrule(lr){3-4}\cmidrule(lr){5-6}
Device & Scale & E1 & E2 & E1 & E2\\\midrule
Kingston & $\times1$ & 0.892 / 0.892 / \textbf{0.892} & 0.901 / 0.901 / \textbf{0.901} & 0.667 / 0.825 / \textbf{0.828} & 0.811 / 0.811 / \textbf{0.812}\\
 & $\times4$ & 0.870 / 0.892 / \textbf{0.892} & 0.900 / 0.900 / \textbf{0.901} & 0.555 / 0.786 / \textbf{0.828} & 0.809 / 0.809 / \textbf{0.812}\\
 & $\times8$ & 0.783 / 0.892 / \textbf{0.892} & 0.901 / 0.901 / \textbf{0.901} & 0.530 / 0.746 / \textbf{0.828} & 0.777 / 0.794 / \textbf{0.812}\\
Garnet & $\times1$ & 0.892 / 0.892 / \textbf{0.892} & 0.901 / 0.901 / \textbf{0.901} & 0.731 / 0.734 / \textbf{0.828} & 0.790 / 0.791 / \textbf{0.812}\\
 & $\times4$ & 0.890 / 0.891 / \textbf{0.892} & 0.892 / 0.892 / \textbf{0.901} & 0.585 / 0.666 / \textbf{0.828} & 0.691 / 0.687 / \textbf{0.812}\\
 & $\times8$ & 0.880 / 0.889 / \textbf{0.892} & 0.859 / 0.859 / \textbf{0.901} & 0.508 / 0.624 / \textbf{0.828} & 0.602 / 0.629 / \textbf{0.812}\\
\bottomrule
\end{tabular}
\end{table}

We finally ask whether the theorems matter for a learning task in which the orientation of the data is ambiguous. StrengthSense~\cite{yang2026strengthsense} records 10 body-worn inertial sensors from 28 subjects performing 13 activities, and UCI-HAR~\cite{anguita2013public} one waist-worn smartphone from 30 subjects performing 6 activities. Per sensor, a window yields eight 3-vectors, and re-mounting a sensor rotates all of them. Encoding E1 puts each direction on one qubit and its magnitude on another, and its features are the magnitudes and the two-body invariants $\langle\bs_i\cdot\bs_j\rangle$. Encoding E2 applies a data rotation to one qubit of a singlet, and its features are two- and four-body invariants, see appendix~\ref{app:enc}. We train a support vector machine on standardised features in the lab orientation and test on sensors rotated by independent Haar-random rotations. Without noise, each quantum model is statistically equivalent to its classical twin within one percentage point, and classical orientation-invariant preprocessing~\cite{yurtman2017activity} is 2.1 percentage points more accurate, so we claim no quantum advantage~\cite{huang2021power,cerezo2025provable,thanasilp2024exponential}. The datasets serve as realistic test beds for noise-induced symmetry breaking.

\begin{figure}[t]
\centering
\includegraphics[width=\textwidth]{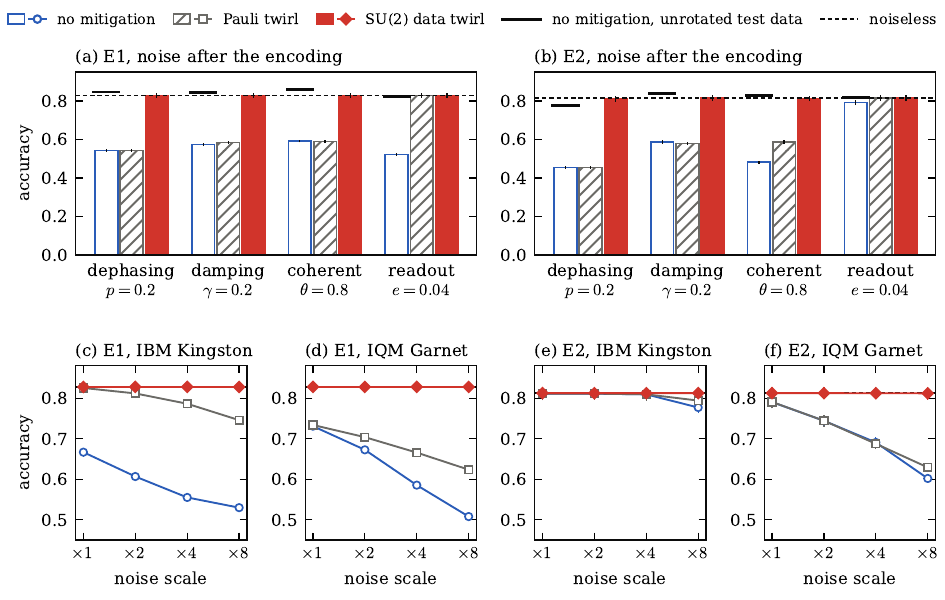}
\caption{UCI-HAR accuracy for 30 subjects with leave-one-subject-out evaluation, Haar-rotated test sensors and exact expectations. Error bars show standard errors over subjects, and dashed lines the noiseless accuracy. Blue open bars and circles are without mitigation, grey hatched bars and open squares with the Pauli twirl, and red filled bars and diamonds with the SU(2) data twirl. (a,b)~A single noise channel after the encoding. Black bars mark the unmitigated model on unrotated test data. The noise lets the classifier learn the laboratory frame, so it scores close to or above the noiseless accuracy on unrotated data and collapses once the sensor is rotated. (c) to (f)~Device-calibrated noise against an overall scale factor on all error rates, which are the UCI-HAR columns of Table~\ref{tab:device}. In (e) the three curves nearly coincide at small scale.}\label{fig:uci}
\end{figure}

Figure~\ref{fig:uci}(a,b) first isolates single channels after the encoding. The SU(2) twirl restores the noiseless accuracy for every channel, whereas the Pauli twirl fully repairs only readout and leaves dephasing exactly unchanged. Without mitigation, the classifiers score close to or above the noiseless accuracy on unrotated test data, because the noise marks the laboratory frame, and they collapse once the sensor is rotated. A noise-induced orientation leak of this kind would go unnoticed in a test that does not rotate the data.

We then build per-qubit noise from calibration data of IBM Kingston, with median relaxation time $T_1=287\,\mu$s, dephasing time $T_2=139\,\mu$s and readout errors of about 1\%, and of IQM Garnet, with $T_1=38\,\mu$s, $T_2=9.5\,\mu$s and readout errors of 2.5\%, including relaxation over the gate durations, gate errors and asymmetric readout. Table~\ref{tab:device} and Fig.~\ref{fig:uci}(c) to (f) show that the mix of errors decides which twirl helps. On Kingston the symmetry breaking comes mostly from readout asymmetry and $T_1$ decay, which are shifts, and the Pauli twirl recovers most of it, raising E1 on UCI-HAR from 0.667 to 0.825. On Garnet, $T_2$ is a quarter of $T_1$ and the breaking is dephasing, so the Pauli twirl recovers almost nothing, from 0.731 to 0.734, while the SU(2) twirl reaches the noiseless 0.828 on every device and at every scale. Single-sensor UCI-HAR is far more exposed than ten-sensor StrengthSense. The same pattern holds with finite shots and inside a trainable re-uploading circuit~\cite{perezsalinas2020reuploading} with noise at every time step, where the SU(2) twirl recovers 11 to 15\,pp under dephasing-dominated noise that the Pauli twirl cannot. These results are given in appendix~\ref{app:results}.

\section{Discussion}\label{sec:discussion}

The Pauli twirl and the SU(2) twirl remove different parts of the error. The Pauli twirl removes shifts and is cheap where it applies, but it cannot remove anisotropy, including dephasing, and it cannot pass through non-Clifford data rotations. The data-level SU(2) twirl inserts no gates and removes every non-symmetric first-order error at every depth. What it leaves is a depolarizing attenuation, which at the end of the circuit is an invertible distortion and, for two- and three-body features, an affine map. Where Clifford layers allow it, the two twirls can be combined, and in our simulations the combination never lowered accuracy by more than 0.6\,pp. For SU(2), this answers the question raised in Ref.~\cite{tuysuz2024symmetry}.

The reduction to depolarizing noise depends on how the symmetry acts on the qubits. Rotating the input restores invariance for any group, but the averaged noise is depolarizing only if the group acts on every qubit by local unitaries that form a unitary 2-design, as SU(2) and its octahedral subgroup do. For an image symmetry such as the rotation by $90^\circ$ in Ref.~\cite{sein2025image}, the group permutes the qubits, and averaging only spreads each noise channel over the qubits of an orbit.

The price of the twirl grows with the circuit. A feature that passes through $N$ noise locations of fidelity $F$ is attenuated roughly by $(2F-1)^N$, and the number of shots grows by the inverse square of this factor, as for any method that reduces noise to a known depolarizing channel~\cite{cai2023quantum}. Van Rossum \emph{et al.}~\cite{vanrossum2026exploiting} found that twirling can hurt when a variational model is trained under noise, because biased or non-unital noise can guide the optimizer while uniform noise shrinks the gradients. Our setting is different. The models here are trained without noise and the twirl acts at inference, where the aim is an output that does not depend on the orientation of the data and can be predicted from calibration. The uniform shrinking they identify is the attenuation described above, and it is the price of this predictability. In the classification study, twirled features under damping needed about twice the shots of noiseless features, in line with this estimate, as shown in appendix~\ref{app:results}. Mitigation methods that need a noise model, such as probabilistic error cancellation or extrapolation~\cite{temme2017error,cai2023quantum}, could use the one-parameter model directly, without tomography. We have not tested this combination here. Theorem~\ref{thm:main} loses its force once $\varepsilon$ approaches one, and it does not cover non-Markovian noise. On the device used here, decoherence during a pulse does not depend on the rotation angle, and only amplitude-dependent errors enter Proposition~\ref{prop:inputdep}. The hardware test uses two qubits and three layers, and compilation merges the layers.

\section{Conclusion}\label{sec:conclusion}

Rotating the classical input of an SU(2)-equivariant circuit by a fresh random rotation in every shot reaches every noise location at no gate cost. It turns arbitrary local noise into depolarizing noise with the same average gate fidelity up to a bounded second-order residual, and at the end of the circuit the twirled output follows exactly from the ideal one. Natural next steps are hardware tests with the layer structure preserved by the compiler, deeper circuits, combinations with model-based error mitigation, and other continuous groups that act locally on the qubits.

\ack{We acknowledge the computational resources provided by the Aalto Science-IT project through the Triton cluster. The hardware experiment used the IQM Garnet processor through the publicly available IQM Resonance cloud service. The authors declare no conflict of interest.

During the preparation of this manuscript, the authors used Claude (Anthropic, model Claude Opus 5.5, through the Claude Code command-line tool) to help draft and edit the text, restructure the presentation of the proofs, search the literature, and write the simulation, analysis and plotting code. The tool worked on instructions from the authors, who defined the research questions, the theorems to be proved and the experiments, and who ran the hardware experiment. The authors checked every proof line by line, reproduced all numerical results by running the code, compared every number in the text with the code output, and take full responsibility for the content. All figures were produced by this code from the raw simulation and hardware data, and no figure was generated or modified by a generative image model.}

\funding{This research received no specific funding.}

\roles{Zeyu Yang conceived the study, developed the theory, wrote the code, ran the simulations and the hardware experiment, prepared the figures and wrote the original draft. Yu Xiao supervised the work and reviewed and edited the manuscript.}

\data{The StrengthSense~\cite{yang2026strengthsense} and UCI-HAR~\cite{anguita2013public} datasets used in this study are publicly available. The simulation and hardware data and the code that produces them will be deposited in a public repository upon publication, and are available from the authors upon reasonable request until then.}

\appendix
\makeatletter
\renewcommand\@seccntformat[1]{\csname appfmt@#1\endcsname}
\newcommand\appfmt@section{Appendix~\thesection.\quad}
\newcommand\appfmt@subsection{\thesubsection\quad}
\newcommand\appfmt@subsubsection{\thesubsubsection\quad}
\makeatother

\section{Covariant encodings}\label{app:enc}

\begin{figure}[t]
\centering
\includegraphics[width=0.6\textwidth]{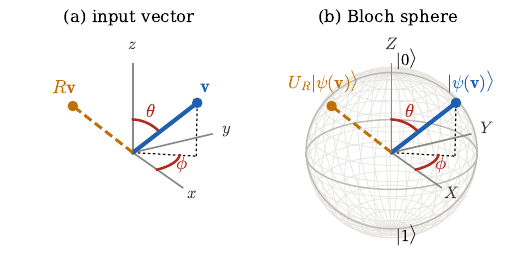}
\caption{The simplest covariant encoding of a 3-vector. (a)~The direction of $\vv$ is fixed by the polar angle $\theta$ from the $z$ axis and the azimuth $\phi$ in the $xy$ plane. A change of reference frame turns $\vv$ into $R\vv$. (b)~The state $|\psi(\vv)\rangle$ of Eq.~\eqref{eq:state} has the Bloch vector $\vv/|\vv|$. The rotated input gives $U_R|\psi(\vv)\rangle$, whose Bloch vector is rotated by the same $R$.}\label{fig:encoding}
\end{figure}

The simplest covariant encoding, Fig.~\ref{fig:encoding}, puts the direction of $\vv$ on one qubit. With $\theta=\arccos(v_z/|\vv|)$ and $\phi=\arg(v_x+iv_y)$,
\begin{equation}\label{eq:state}
|\psi(\vv)\rangle=\cos\tfrac\theta2\,|0\rangle+e^{i\phi}\sin\tfrac\theta2\,|1\rangle=R_z(\phi)R_y(\theta)|0\rangle ,
\end{equation}
whose Bloch vector is $\vv/|\vv|$, with $R_y(\alpha)=e^{-i\alpha Y/2}$ and $R_z(\alpha)=e^{-i\alpha Z/2}$. Since $U_R$ rotates Bloch vectors by $R$, $|\psi(R\vv)\rangle\langle\psi(R\vv)|=U_R|\psi(\vv)\rangle\langle\psi(\vv)|U_R^\dagger$, which is the covariance of Eq.~\eqref{eq:equiv}. Products of covariant states are covariant, and so are states prepared by equivariant gates from an invariant state such as the singlet $|\Psi^-\rangle$.

Encoding E1 puts the direction $\hat\vv$ on one qubit as in Eq.~\eqref{eq:state} and the magnitude, as an angle $g(|\vv|)=2\arctan(|\vv|/\Theta)$ with $\Theta$ the median training magnitude, on another. Its degree-2 feature is $\langle\bs_i\cdot\bs_j\rangle=\hat\vv_i\cdot\hat\vv_j$. Encoding E2 prepares $(U(\vv)\otimes I)|\Psi^-\rangle$ with $U(\vv)=e^{-ig(|\vv|)\hat\vv\cdot\bs/2}$. Since $U_RU(\vv)U_R^\dagger=U(R\vv)$ and $(U_R\otimes U_R)|\Psi^-\rangle=|\Psi^-\rangle$, it is covariant. Its pair correlation tensor is $T=-R(U(\vv))$, where $R(V)$ is the rotation that a single-qubit unitary $V$ induces on Bloch vectors, and its single-qubit marginals are $I/2$. For two vectors $\vv_i$ and $\vv_j$, held by qubits 1, 2 and 3, 4, the degree-4 feature is
\begin{equation}\label{eq:fourbody}
\langle(\bs_1\cdot\bs_3)(\bs_2\cdot\bs_4)\rangle=\tr(R_iR_j^\top)=4q_{ij}^2-1,
\end{equation}
where $R_i=R(U(\vv_i))$, $U_i=U(\vv_i)$ and $q_{ij}=\cos\tfrac{g_i}2\cos\tfrac{g_j}2+\sin\tfrac{g_i}2\sin\tfrac{g_j}2\;\hat\vv_i\cdot\hat\vv_j$ is the identity component of $U_iU_j^\dagger$, because $\tr[R(V)]=4v_0^2-1$ for $V\in\mathrm{SU}(2)$ with $v_0=\tfrac12\tr(V)$. Per sensor, E1 thus gives the eight magnitude features $\langle Z\rangle=\cos g$ of the magnitude qubits and the 28 pair features $\langle\bs_i\cdot\bs_j\rangle=\hat\vv_i\cdot\hat\vv_j$ of the eight directions. E2 gives the eight features $\langle\bs_1\cdot\bs_2\rangle=-\tr(R_i)=1-4\cos^2\tfrac{g_i}2$ within each pair and the 28 four-body features of Eq.~\eqref{eq:fourbody}. The magnitude qubits are not rotated. The noise models used here keep $\langle Z\rangle$ an affine function of $\cos g$, so standardisation removes their effect on these features. Amplitude damping commutes with $R_z$, so with a virtual $R_z$, damping after $R_y$ in E1 equals damping at the end of the encoding, and Theorem~\ref{thm:terminal} applies.

\section{Rotation averages}\label{app:aux}

Here $\Ad_{U_R}(\rho)=U_R\rho U_R^\dagger$ is the rotation of a single qubit, which maps Bloch vectors $\vr\mapsto R\vr$. The rotated qubit channel $\Ad_{U_R}^{-1}\,\mathcal N\,\Ad_{U_R}$ therefore maps $\vr\mapsto R\vr\mapsto AR\vr+\vt\mapsto R^\top(AR\vr+\vt)$, so
\begin{equation}\label{eq:rotchannel}
(A,\vt)\;\xrightarrow{\;R\;}\;(R^\top AR,\;R^\top\vt).
\end{equation}
Averaging over $R$ with the following lemma gives Eq.~\eqref{eq:su2}.

\begin{lemma}[First moments]\label{lem:haar}
Let $G$ be SO(3) with the Haar measure, or the group $\mathcal O$ of the 24 rotations of a regular octahedron with the uniform measure, and write $\mathbb E_{R\in G}[\,\cdot\,]$ for the average over $G$. Then for every real $3\times3$ matrix $M$
\begin{align}
\mathbb E_{R\in G}[R]&=0,\nonumber\\
\mathbb E_{R\in G}[R^\top MR]&=\mathbb E_{R\in G}[RMR^\top]=\tfrac13\tr(M)\,I.\label{eq:mom}
\end{align}
\end{lemma}

\begin{proof}
Both groups contain the rotations $S_1$ and $S_2$ by $\pi$ about the first and second coordinate axes, whose diagonal entries are $(1,-1,-1)$ and $(-1,1,-1)$, and the rotation $C$ by $120^\circ$ about $(1,1,1)$, which permutes the axes cyclically. Let $\bar R=\mathbb E[R]$. The substitution $R\mapsto SR$ gives $S\bar R=\bar R$ for every $S\in G$. With $S=S_1$ the second and third rows of $\bar R$ vanish, and with $S=S_2$ the first and third rows. Hence $\bar R=0$. Let $K=\mathbb E[R^\top MR]$. The substitution $R\mapsto RS$ gives $S^\top KS=K$. For $S_1$ this reads $K_{ab}=s_as_bK_{ab}$ with $s=(1,-1,-1)$, so $K_{12}=K_{13}=0$, and $S_2$ gives $K_{23}=0$. The cyclic $C$ makes the three diagonal entries equal, so $K=\nu I$, and $3\nu=\tr(K)=\tr(M)$. The last average follows by $R\mapsto R^\top$.
\end{proof}

For the correlation tensor $T^{(S)}$ of a set $S$ of $k$ qubits, $U_R^\dagger\sigma^aU_R=\sum_bR_{ab}\sigma^b$ and covariance give
\begin{equation}\label{eq:Trot}
T^{(S)}(Rx)=R^{\otimes k}\,T^{(S)}(x).
\end{equation}
The operator $P_k=\int dR\,R^{\otimes k}$, with $dR$ the Haar measure on SO(3), is the orthogonal projector onto the space $\Inv_k$ of Sec.~\ref{sec:terminal}. The space $\Inv_2$ is spanned by $\delta$ with $\langle\delta,\delta\rangle=3$, and $\Inv_3$ by $\lc$ with $\langle\lc,\lc\rangle=6$, so $P_2=\tfrac13\delta\delta^\top$ and $P_3=\tfrac16\lc\lc^\top$. We also use the Leibniz formula $M^{\otimes3}\lc=|M|\,\lc$ and, in vectorised form, $M^{\otimes2}\delta=MM^\top$.

\section{Noise anywhere in the circuit: proofs of the propositions and numerical checks}\label{app:props}

\subsection{Proof of Proposition~\ref{prop:tight}}

Dephasing has $\vt=0$ and a diagonal $A$ with entries $1-2p$, $1-2p$ and $1$. Two dephasing channels with no gate in between compose to one channel with matrix $A^2$ acting at the end of the circuit. Theorem~\ref{thm:terminal} with $A_1=A^2$, $A_2=I$ and $\langle\bs_1\cdot\bs_2\rangle=\vr_1\cdot\vr_2$ gives $f_{\rm tw}=\tfrac13\tr(A^2)\,\vr_1\cdot\vr_2$, with
\begin{equation*}
\tfrac13\tr(A^2)=\tfrac13\big[2(1-2p)^2+1\big]=1-\tfrac83p+\tfrac83p^2 .
\end{equation*}
In $f_{\rm dep}$ each channel is replaced by $\mathcal D_\lambda$ with $\lambda=\tfrac13\tr(A)=1-\tfrac43p$, so $f_{\rm dep}=\lambda^2\,\vr_1\cdot\vr_2$ with $\lambda^2=1-\tfrac83p+\tfrac{16}9p^2$. Subtracting,
\begin{equation*}
f_{\rm tw}-f_{\rm dep}=\Big(\tfrac83-\tfrac{16}9\Big)p^2\;\vr_1\cdot\vr_2=\tfrac89\,p^2\;\vr_1\cdot\vr_2 .\qquad\square
\end{equation*}

\subsection{Proof of Proposition~\ref{prop:inputdep}}

The derivation of Eq.~\eqref{eq:propagate} uses only the equivariance of the layers, so with input-dependent noise $\tilde f(Rx)=h(\mathcal A_1,\dots,\mathcal A_J)$ with $\mathcal A_j=\Ad_R^{-1}\mathcal N_j(Rx)\Ad_R$ and $h$ as in the proof of Theorem~\ref{thm:main}. A noisy layer that is itself equivariant can be placed into $\mathcal U_j$ before this step, which proves the last statement. Let $\mathcal B_j=\Ad_R^{-1}\mathcal M_j\Ad_R$. Replacing one location at a time,
\begin{align*}
&h(\mathcal A_1,\dots,\mathcal A_J)-h(\mathcal B_1,\dots,\mathcal B_J)\\
&\qquad=\sum_{j=1}^J h\big(\mathcal B_1,\dots,\mathcal B_{j-1},\;\mathcal A_j-\mathcal B_j,\;\mathcal A_{j+1},\dots,\mathcal A_J\big).
\end{align*}
In the $j$th term all other maps are channels, so the term is at most $\|O\|_\infty\dnorm{\mathcal A_j-\mathcal B_j}$, and by unitary invariance $\dnorm{\mathcal A_j-\mathcal B_j}=\dnorm{\mathcal N_j(Rx)-\mathcal M_j}\le\delta_j$. Averaging over $R$ gives $|f_{\rm tw}-f^{\mathcal M}_{\rm tw}|\le\|O\|_\infty\sum_j\delta_j$, and Theorem~\ref{thm:main} for the $\mathcal M_j$ gives $|f^{\mathcal M}_{\rm tw}-f^{\mathcal M}_{\rm dep}|\le2\|O\|_\infty(e^\varepsilon-1-\varepsilon)$. The triangle inequality combines the two. $\square$

\subsection{Numerical checks}

The checks of Fig.~\ref{fig:deep} use product quadratures on SU(2) with 4\,400 to 90\,944 nodes, whose invariance error is below $10^{-15}$, and exact diamond norms. Each point averages three inputs and the observables $\bs_1\cdot\bs_2$, $\bs_2\cdot\bs_3$ and $\bs_1\cdot(\bs_2\times\bs_3)$. At the largest noise, $|f_{\rm tw}-f_{\rm dep}|$ amounts to 1 to 15\% of $|f_{\rm tw}-f|$ for incoherent noise. For Proposition~\ref{prop:inputdep} we use three qubits, three layers of data rotations and exchange gates and the observable $\bs_1\cdot\bs_2$, with a quadrature of 5\,808 nodes. A coherent error $R_z(\kappa u_q)$ after each data rotation, with fixed weights $u=(1,-0.6,0.4)$, gives $|f_{\rm tw}-f_{\rm dep}|\propto\kappa^{2.00}$. The same error with the input-dependent angle $\kappa u_q(R\hat\vv_q)_z$ gives $|f_{\rm tw}-f^{\mathcal M}_{\rm dep}|\propto\kappa^{1.02}$, well below the bound of Eq.~\eqref{eq:inputdep}. An over-rotation of every data gate by the factor $1+\kappa$ leaves the untwirled output exactly invariant, with an orientation spread below $4\times10^{-16}$.

\section{Proof of Theorem~\ref{thm:terminal}}\label{app:two}

A channel $(A,\vt)$ acts on observables as $\mathcal N^\dagger(\sigma^a)=\sum_bA_{ab}\sigma^b+t_aI$. Let $T_{bc}=\langle\sigma_i^b\sigma_j^c\rangle_x$ and $\vr_i=\langle\bs_i\rangle_x$. In the Heisenberg picture,
\begin{align*}
\langle\bs_i\cdot\bs_j\rangle^{\rm noisy}_x
&=\sum_a\Big\langle\Big(\sum_bA_{i,ab}\sigma_i^b+t_{i,a}\Big)\Big(\sum_cA_{j,ac}\sigma_j^c+t_{j,a}\Big)\Big\rangle_x\\
&=\tr\big[A_i^\top A_j\,T^\top\big]+\vt_j^\top A_i\vr_i+\vt_i^\top A_j\vr_j+\vt_i\cdot\vt_j .
\end{align*}
At $Rx$, Eq.~\eqref{eq:Trot} gives $T\mapsto RTR^\top$ and $\vr\mapsto R\vr$, and Lemma~\ref{lem:haar} gives $\int dR\,RTR^\top=\tfrac13\tr(T)\,I$ and $\int dR\,R\vr=0$. With $\tr(T)=\langle\bs_i\cdot\bs_j\rangle_x$,
\begin{equation*}
\int\!dR\;\langle\bs_i\cdot\bs_j\rangle^{\rm noisy}_{Rx}=\tfrac13\tr\big[A_i^\top A_j\big]\,\langle\bs_i\cdot\bs_j\rangle_x+\vt_i\cdot\vt_j ,
\end{equation*}
which is Eq.~\eqref{eq:two}.

For the triple product $\sum_{abc}\lc_{abc}\sigma_i^a\sigma_j^b\sigma_l^c$ we insert $\mathcal N^\dagger$ in each factor and sort the terms by the number of shifts. The term without shift contains the three-body tensor $T^{(ijl)}$, whose average is $P_3T^{(ijl)}=\tfrac16\lc\,\langle\bs_i\cdot(\bs_j\times\bs_l)\rangle_x$. It therefore becomes $d_{ijl}\langle\bs_i\cdot(\bs_j\times\bs_l)\rangle_x$ with
\begin{equation}\label{eq:dmixed}
d_{ijl}=\tfrac16\textstyle\sum_{abc}\sum_{a'b'c'}\lc_{abc}\,\lc_{a'b'c'}\,A_{i,aa'}A_{j,bb'}A_{l,cc'} ,
\end{equation}
which equals $|A|$ for identical channels by the Leibniz formula. The terms with two shifts are linear in one Bloch vector and average to zero. A term with one shift on qubit $l$ averages to $\tfrac13\langle\bs_i\cdot\bs_j\rangle_x\sum_{abc}\lc_{abc}(A_iA_j^\top)_{ab}t_{l,c}$, which vanishes if $\vt_l=0$, and also if $A_i=A_j$, because $A_iA_i^\top$ is symmetric. The term with three shifts is $\vt_i\cdot(\vt_j\times\vt_l)$, which vanishes for unital and for identical channels. This proves Eq.~\eqref{eq:three}. \qed

\section{Proof of Theorem~\ref{thm:degree}}\label{app:degree}

The proof rests on a reduction to a diagonal matrix.

\begin{lemma}[Reduction]\label{lem:reduce}
Let $\Lambda$ be the diagonal matrix whose diagonal entries are the singular values of $A$ and $s=\pm1$ the sign of $|A|$. Then $\Phi_k=s^k\,P_k\Lambda^{\otimes k}P_k|_{\Inv_k}$.
\end{lemma}

\begin{proof}
Write $A=Q_1DQ_2$ with rotations $Q_1,Q_2$ and a diagonal $D$. A rotation by $\pi$ flips two signs of $D$ and can be absorbed into $Q_1$, so $D=\Lambda I_s$, where $I_s$ is the identity with its last entry replaced by $s$. For $C\in\Inv_k$,
\begin{equation*}
\Phi_kC=P_k\big(Q_2^\top\big)^{\otimes k}D^{\otimes k}\big(Q_1^\top\big)^{\otimes k}C=P_kD^{\otimes k}C=P_k\Lambda^{\otimes k}\,I_s^{\otimes k}C=s^k\,P_k\Lambda^{\otimes k}C .
\end{equation*}
The second step uses $(Q_1^\top)^{\otimes k}C=C$ and $P_k(Q_2^\top)^{\otimes k}=P_k$, which is the substitution $R\mapsto RQ_2$ in $P_k$. The last step uses that $I_s^{\otimes k}$ leaves products of deltas unchanged and multiplies $\lc$ by $|I_s|=s$, and that elements of $\Inv_k$ contain one $\lc$ for odd $k$ and none for even $k$. Finally $C=P_kC$.
\end{proof}

\begin{proof}[Proof of Theorem~\ref{thm:degree}]
By Lemma~\ref{lem:reduce}, $s^k\Phi_k$ equals $P_k\Lambda^{\otimes k}P_k$ restricted to $\Inv_k$. The matrix $\Lambda^{\otimes k}$ is diagonal, and its diagonal entries are products of $k$ singular values of $A$. For a unit vector $C\in\Inv_k$,
\begin{equation*}
s_{\min}^k\le\big\langle C,\,s^k\Phi_kC\big\rangle=\big\langle C,\,\Lambda^{\otimes k}C\big\rangle\le s_{\max}^k ,
\end{equation*}
and the eigenvalues of the symmetric matrix $s^k\Phi_k$ are values of this form, which proves Eq.~\eqref{eq:spec} and the sign.

For $k=2$ and $k=3$, $\Inv_k$ is one-dimensional and $\Phi_k$ is a number. With $D=\Lambda I_s$ as above,
\begin{equation*}
\Phi_2=\frac{\langle\delta,D^{\otimes2}\delta\rangle}{\langle\delta,\delta\rangle}=\frac{\tr(D^2)}{3}=c,\qquad
\Phi_3=\frac{\langle\lc,D^{\otimes3}\lc\rangle}{\langle\lc,\lc\rangle}=\frac{6|D|}{6}=|A| .
\end{equation*}
For $k=5$, $\Inv_5$ is spanned by $\lc\otimes\delta$ and its slot permutations. Write $D^2=cI+D_0$ with $\tr(D_0)=0$. Then
\begin{align*}
P_5D^{\otimes5}(\lc\otimes\delta)&=P_5\big[(D^{\otimes3}\lc)\otimes(D^{\otimes2}\delta)\big]
=|A|\;P_5\big(\lc\otimes D^2\big)\\
&=|A|\;\big[c\,\lc\otimes\delta+P_5(\lc\otimes D_0)\big]
=c\,|A|\;\lc\otimes\delta .
\end{align*}
The last step uses $P_5(\lc\otimes D_0)=\lc\otimes\int dR\,RD_0R^\top=\lc\otimes\tfrac13\tr(D_0)\,I=0$ by Lemma~\ref{lem:haar}. The same holds for every slot permutation, so $\Phi_5=c\,|A|$.

For even $k\ge4$ let $M=D^2$ and consider $C_1=\delta_{12}\delta_{34}\Gamma$ and $C_2=\delta_{13}\delta_{24}\Gamma$, where $\Gamma$ is a fixed product of deltas on the remaining $k-4$ slots. The map $D^{\otimes k}$ replaces every delta of $C_1$ by $M$, so
\begin{alignat*}{2}
\langle C_1,D^{\otimes k}C_1\rangle&=(\tr M)^{k/2},&\qquad \langle C_1,C_1\rangle&=3^{k/2},\\
\langle C_2,D^{\otimes k}C_1\rangle&=\tr(M^2)\,(\tr M)^{k/2-2},&\qquad \langle C_2,C_1\rangle&=3^{k/2-1}.
\end{alignat*}
If $\Phi_k=\phi$ on $\Inv_k$, then $\langle C',D^{\otimes k}C\rangle=\phi\langle C',C\rangle$ for all $C,C'\in\Inv_k$, and the two rows give
\begin{equation*}
\phi=\frac{(\tr M)^{k/2}}{3^{k/2}}=\frac{\tr(M^2)\,(\tr M)^{k/2-2}}{3^{k/2-1}},
\end{equation*}
that is, $3\tr(M^2)=(\tr M)^2$. By the Cauchy-Schwarz inequality this holds only if all eigenvalues of $M$ are equal, so $A^\top A=Q_2^\top MQ_2\propto I$. For odd $k\ge7$ the same argument works with an extra factor $\lc$ in $C_1$ and $C_2$, which contributes the common factor $6|A|$ to both rows.
\end{proof}

\section{Noise at the end of the circuit: general form and checks}\label{app:general}

Let $S$ be a set of $k$ qubits with local channels $(A_l,\vt_l)$ and $C\in\Inv_k$, and write $\eta_{S,C}=\langle C,T^{(S)}\rangle$ for the ideal feature. Expanding the product of $k$ adjoint channels, the factors that keep a Pauli operator form a subset $S'\subseteq S$ and the others contribute their shift. Using Eq.~\eqref{eq:Trot} and $\int dR\,R^{\otimes j}=P_j$,
\begin{equation}\label{eq:A1}
\eta^{\rm tw}_{S,C}=\!\!\sum_{\substack{S'\subseteq S\\|S'|\ne1}}\!\Big\langle P_{|S'|}\big(\textstyle\bigotimes_{l\in S'}A_l^{\!\top}\big)C[\vt_{S\setminus S'}],\;T^{(S')}\Big\rangle ,
\end{equation}
where $C[\vt_{S\setminus S'}]$ is $C$ with every slot $l\notin S'$ contracted with $\vt_l$. Stacking all features gives $\eta^{\rm tw}=\mathcal L\eta+\beta$, where $\beta$ collects the terms without a correlation tensor. The matrix $\mathcal L$ is block lower-triangular in the subset order and block diagonal if every $\vt_l=0$, with diagonal blocks $P_k(\bigotimes_{l\in S}A_l^{\!\top})|_{\Inv_k}$. For identical channels this is $\Phi_k$ of Eq.~\eqref{eq:Phi}, because for $C\in\Inv_k$
\begin{equation*}
\int\!dR\,\big(RA^\top R^\top\big)^{\otimes k}C=\int\!dR\,R^{\otimes k}\big(A^\top\big)^{\otimes k}C=P_k\big(A^\top\big)^{\otimes k}C .
\end{equation*}
Expanding $A^\top A=cI+M_0$ shows that terms linear in $M_0$ are annihilated by $P_k$, so in general $\Phi_k=\mu_k\,\id+O(\|A^\top A-cI\|^2)$, with $\mu_k=c^{k/2}$ for even $k$ and $\mu_k=|A|\,c^{(k-3)/2}$ for odd $k$.

For the four-body E2 features, let $M_0=A^\top A-cI$, $\mathbf m=A^\top\vt$ and split each pair tensor $T_\alpha$, $T_\beta$ into its trace, antisymmetric and traceless-symmetric parts, with overlaps $\Omega_0$, $\Omega_1$ and $\Omega_2$ that sum to $\Omega=\tr(T_\alpha T_\beta^\top)$. A rotation of the input turns each pair tensor $T$ into $RTR^\top$, which leaves the three parts separately invariant. They have dimensions 1, 3 and 5, and the Schur orthogonality relations for these parts give
\begin{equation}\label{eq:four}
\int\!dR\,\langle(\bs_1\cdot\bs_3)(\bs_2\cdot\bs_4)\rangle^{\rm noisy}
=c^2\,\Omega+\tr(M_0^2)\Big(\tfrac13\Omega_0+\tfrac1{30}\Omega_2-\tfrac16\Omega_1\Big)+\tfrac13|\mathbf m|^2\big[\tr(T_\alpha)+\tr(T_\beta)\big]+|\vt|^4 .
\end{equation}
The anisotropy reweights the irreducible components. For amplitude damping at $\gamma=0.2$, $c^2=0.558$ and $\tr(M_0^2)=0.017$. A Monte-Carlo check over random channels agrees within two standard errors. On an entangled four-qubit covariant state with four different random channels, the closed form of Eq.~\eqref{eq:A1} agrees with Monte-Carlo twirling for two-, three- and four-body observables within 1.3 standard errors. For $k=2$, 3 and 5, $\Phi_k$ is scalar to $10^{-16}$, the fitted second-order exponents of the non-scalar part are 2.00, 1.99 and 2.00 for $k=4$, 6 and 7, and over 200 random channels per $k$ no eigenvalue lies below $s_{\min}^k$.

\begin{figure}[t]
\centering
\includegraphics[width=\textwidth]{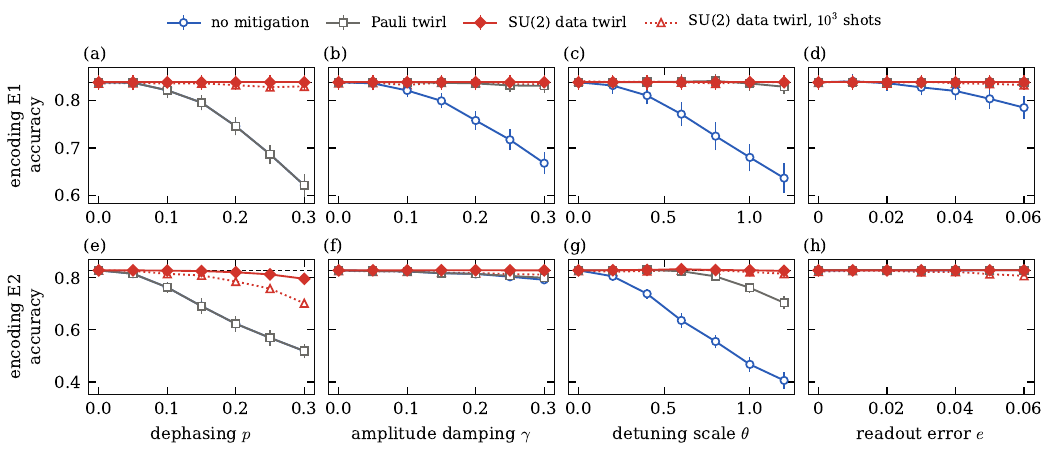}
\caption{Theorems~\ref{thm:terminal} and~\ref{thm:degree} on a synthetic six-class task with noise at the end of the encoding, for the two covariant encodings of appendix~\ref{app:enc}. The top row uses encoding E1 and the bottom row encoding E2, with the features listed in appendix~\ref{app:enc}. Accuracies are for Haar-rotated test data, averaged over 5 seeds with exact expectations unless marked, and dashed lines mark the noiseless accuracy. Readout errors are $P(1|0)=e$ and $P(0|1)=2.5e$, and the coherent error is $R_z(\theta u_q)$ with a fixed $u_q\in[-1,1]$ per qubit. Under dephasing, panels (a) and (e), the unmitigated and Pauli-twirled features are identical, so the two curves coincide. The SU(2) twirl stays at the noiseless accuracy everywhere except for E2 under strong dephasing in panel (e), where the four-body features are the non-scalar case $k=4$ of Theorem~\ref{thm:degree}.}\label{fig:synth}
\end{figure}

In the synthetic task, each of six classes is defined by four template vectors with random directions and lengths in $[0.6,2]$. Samples add isotropic Gaussian jitter with a standard deviation of 0.5, with 400 samples per class, half of them for training, over 5 task seeds. We train on the original orientation and test on randomly rotated samples. Figure~\ref{fig:synth} shows that the SU(2) twirl holds the noiseless accuracy of 0.838 for E1 and 0.829 for E2 under dephasing, damping, coherent detuning and asymmetric readout. The Pauli twirl repairs readout and the shift of damping but has no effect on dephasing. For the four-body features under strong dephasing, accuracy falls to 0.821 at $p=0.2$ and 0.796 at $p=0.3$, as Theorem~\ref{thm:degree} predicts, while the two-body features stay exact.

\section{Hardware details}\label{app:hw}

\begin{figure}[t]
\centering
{\footnotesize\noindent
\begin{minipage}[t]{0.36\textwidth}\raggedright (a) octahedral group\end{minipage}\hspace{0.04\textwidth}
\begin{minipage}[t]{0.33\textwidth}\raggedright (b) rotated inputs $Rx_0$\end{minipage}\par\smallskip\noindent
$\vcenter{\hbox{\includegraphics[width=0.36\textwidth]{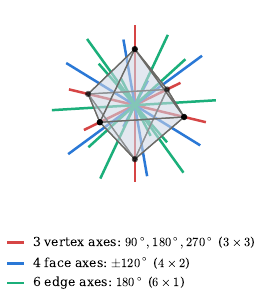}}}$\hspace{0.04\textwidth}
$\vcenter{\hbox{\includegraphics[width=0.33\textwidth]{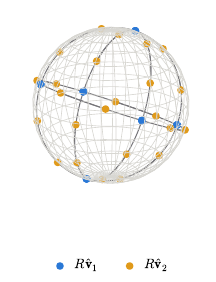}}}$\par}
\caption{Rotations used on hardware. (a)~The 24 rotations that map a regular octahedron onto itself, which form the rotation group of the cube. They are the identity, three rotations by $90^\circ$, $180^\circ$ and $270^\circ$ about each of the 3 axes through opposite vertices, two rotations by $\pm120^\circ$ about each of the 4 axes through opposite faces, and one rotation by $180^\circ$ about each of the 6 axes through opposite edge midpoints. (b)~The 24 rotated inputs run on hardware, obtained from the octahedral group composed with one random offset. The first vector lies on a vertex axis and is mapped to the 6 vertex directions, each hit four times. The second is mapped to 24 distinct directions.}\label{fig:octa}
\end{figure}

Instead of Haar-random rotations the hardware run uses the 24 rotations of Fig.~\ref{fig:octa}. By Lemma~\ref{lem:haar} their first moments equal the Haar ones, which is all that the first-order statement of Theorem~\ref{thm:main} uses. Higher orders differ slightly from the Haar average.

The hardware run used physical qubits 11 and 16 of Garnet on 10 November 2026, chosen by the reported fidelities. Their readout errors measured in the session are $P(1|0)=0.9\%$ and $1.3\%$ and $P(0|1)=2.4\%$ and $2.2\%$. The calibrated depolarizing parameters are $\lambda=0.9958$ and $0.9987$ per single-qubit gate and $0.9970$ per controlled-Z (CZ) gate, the latter from $\lambda=(4F-1)/3$. Circuits were compiled at optimization level 3 into three CZ gates and four layers of single-qubit gates per qubit, in which the injected $R_z$ becomes a virtual frame change, and submitted in three jobs. The two qubits are physically coupled, so no SWAP gates were needed~\cite{punch2026balanced}. Without the twirl, the 24 outputs spread around their own mean by 0.32 and 0.39 beyond shot noise at $\varphi=-0.6$ and $+0.6$, with $\chi^2$ values of 205 and 291 for 23 degrees of freedom, against 24 degrees of freedom for the comparison with the depolarizing prediction in Sec.~\ref{sec:hw}, and by 0.10 with $p=0.012$ at $\varphi=0$. The design error of the octahedral average, 0.012, was estimated by simulation. A simulated power analysis with the vendor's Garnet noise model over 20 repetitions showed beforehand that this shot budget resolves the predicted effects, and an earlier pilot on the same pair with six $Z$-basis circuits agreed with the full run within two standard errors. Closed-form features agree with gate-level simulation to $4\times10^{-15}$.

\section{Classification: details and further results}\label{app:results}

StrengthSense records 10 sensors at 52\,Hz, which gives 8\,434 windows of 2\,s with 50\% overlap, and UCI-HAR one smartphone at 50\,Hz, which gives 10\,299 windows of 2.56\,s. Per sensor, a window yields four segment means of acceleration and four of angular velocity. We evaluate leave-one-subject-out (LOSO) with a radial-basis-function support vector machine on standardised features. Test sensors are rotated independently, by Haar-random rotations or by fixed angles. Finite-shot results draw $\pm1$ outcomes per measurement basis. Without noise, all invariant models are exactly flat in the rotation angle. Each quantum model is equivalent to its classical twin, with a difference of $+0.48$\,pp between E1 and C-inv, 90\% confidence interval $[0.26,0.70]$, and of $-0.16$\,pp between E2 and C-inv+, interval $[-0.51,0.19]$, from paired two one-sided tests with $p=2\times10^{-4}$. Table~\ref{tab:loso} lists the baselines.

\begin{table}[t]
\caption{LOSO accuracy without noise on StrengthSense with 28 subjects and 5 rotation seeds and on UCI-HAR with 30 subjects and 3 rotation seeds. C-inv denotes the same invariants computed classically, and C-inv+ adds the E2 invariants. OI-stats is classical orientation-invariant preprocessing~\cite{yurtman2017activity}. C-stats are sensor-frame statistics, without and with rotation augmentation. Macro-F1 is the F1 score averaged over classes. Empty cells were not computed.}\label{tab:loso}
\centering
\begin{tabular}{lcccccc}
\toprule
 & \multicolumn{3}{c}{StrengthSense} & \multicolumn{3}{c}{UCI-HAR}\\ \cmidrule(lr){2-4}\cmidrule(lr){5-7}
Method & Acc.\ $0^\circ$ & Acc.\ Haar & Macro-F1 Haar & Acc.\ $0^\circ$ & Acc.\ Haar & Macro-F1 Haar\\\midrule
E1 & 0.892 & 0.892 & 0.870 & 0.828 & 0.828 & 0.825\\
E2 & 0.901 & 0.901 & 0.868 & 0.814 & 0.814 & 0.810\\
C-inv & 0.887 & 0.887 & 0.866 & 0.832 & \textbf{0.832} & 0.831\\
C-inv+ & 0.902 & 0.902 & 0.871 &  &  & \\
OI-stats & \textbf{0.922} & \textbf{0.922} & 0.864 &  &  & \\
C-stats & 0.921 & 0.072 & 0.062 & \textbf{0.875} & 0.310 & 0.274\\
C-stats + aug. & 0.922 & 0.856 & 0.739 & 0.872 & 0.671 & 0.668\\
E2, $10^3$ shots & 0.897 & 0.896 & 0.864 & 0.695 & 0.690 & 0.690\\
\bottomrule
\end{tabular}
\end{table}

\subsection{Single noise channels after the encoding}

Table~\ref{tab:terminal} gives the numbers behind Fig.~\ref{fig:uci}(a,b) and the corresponding results on StrengthSense. E1 returns exactly to its noiseless value, as Theorem~\ref{thm:terminal} predicts, and E2 to within 0.2\,pp, because its four-body features carry only the small second-order correction of Theorem~\ref{thm:degree}. At dephasing $p=0.2$ the Pauli twirl leaves E1 on StrengthSense at 0.378, while the SU(2) twirl gives 0.892. Without mitigation, the UCI-HAR classifiers score between 0.78 and 0.86 on unrotated test data and fall to between 0.45 and 0.79 under rotation. With $10^3$ shots per basis and one fresh rotation per shot, the twirled features at $p=0.2$ stay within 1.5\,pp of the noiseless accuracy for E1 on both datasets and for E2 on StrengthSense, and within 7.3\,pp for E2 on UCI-HAR, while the unmitigated ones lose between 24 and 48\,pp.

\begin{table}[t]
\caption{Haar-rotation LOSO accuracy with noise after the encoding and exact expectations, without mitigation, with the Pauli twirl and with the SU(2) twirl. For pure dephasing the unmitigated and Pauli-twirled features coincide exactly. The noiseless accuracies are 0.892 for E1 and 0.901 for E2 on StrengthSense, and 0.828 and 0.814 on UCI-HAR, which differ slightly from Table~\ref{tab:device} because that table uses a different draw of test rotations. Standard errors are 0.010 on StrengthSense and between 0.007 and 0.015 on UCI-HAR. Empty cells were not computed.}\label{tab:terminal}
\centering
\begin{tabular}{lcccccc}
\toprule
 & \multicolumn{3}{c}{StrengthSense} & \multicolumn{3}{c}{UCI-HAR}\\ \cmidrule(lr){2-4}\cmidrule(lr){5-7}
Setting & None & Pauli & SU(2) & None & Pauli & SU(2)\\\midrule
E1, damping $\gamma=0.05$ & 0.823 & 0.891 & \textbf{0.892} &  &  & \\
E1, damping $\gamma=0.2$ & 0.569 & 0.833 & \textbf{0.892} & 0.573 & 0.584 & \textbf{0.828}\\
E1, dephasing $p=0.05$ & 0.804 & 0.804 & \textbf{0.892} &  &  & \\
E1, dephasing $p=0.2$ & 0.378 & 0.378 & \textbf{0.892} & 0.543 & 0.543 & \textbf{0.828}\\
E1, coherent $\theta=0.8$ &  &  &  & 0.592 & 0.588 & \textbf{0.828}\\
E1, readout $e=0.04$ &  &  &  & 0.522 & \textbf{0.828} & \textbf{0.828}\\
E2, damping $\gamma=0.05$ & 0.897 & 0.897 & \textbf{0.901} &  &  & \\
E2, damping $\gamma=0.2$ & 0.793 & 0.791 & \textbf{0.901} & 0.588 & 0.579 & \textbf{0.814}\\
E2, dephasing $p=0.05$ & 0.818 & 0.818 & \textbf{0.901} &  &  & \\
E2, dephasing $p=0.2$ & 0.541 & 0.541 & \textbf{0.900} & 0.454 & 0.454 & \textbf{0.812}\\
E2, coherent $\theta=0.8$ &  &  &  & 0.482 & 0.586 & \textbf{0.813}\\
E2, readout $e=0.04$ &  &  &  & 0.791 & \textbf{0.814} & \textbf{0.814}\\
\bottomrule
\end{tabular}
\end{table}

\subsection{Shot cost}

\begin{figure}[t]
\centering
\includegraphics[width=0.6\textwidth]{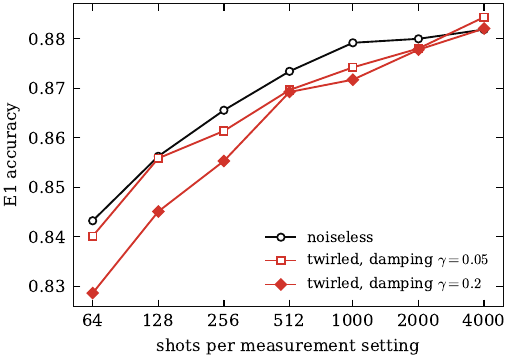}
\caption{E1 accuracy on StrengthSense under Haar rotation against the number of shots per measurement setting, with five-fold evaluation. Black circles are noiseless features, and red squares and diamonds are SU(2)-twirled features under amplitude damping at $\gamma=0.05$ and $0.2$ after the encoding. At $\gamma=0.2$ the twirled features need about twice the shots of noiseless features for the same accuracy, consistent with the factor $c^{-2}\approx1.8$ of Theorem~\ref{thm:terminal}.}\label{fig:shots}
\end{figure}

The twirl leaves the shot noise of each estimate unchanged, but the attenuation of Theorem~\ref{thm:terminal} shrinks the signal. A two-body feature scaled by $c$ needs $c^{-2}$ times the shots for the same signal-to-noise ratio. Figure~\ref{fig:shots} shows that the classification accuracy follows this estimate. Under damping at $\gamma=0.2$, where $c^{-2}\approx1.8$, the twirled features need about twice as many shots per measurement setting as noiseless features to reach the same accuracy.

\subsection{Device-calibrated noise}

At $10^3$ shots per basis, shot noise dominates at nominal device noise, and the twirl changes the UCI-HAR accuracy by between $-0.9$ and $+4.2$\,pp. With exact expectations, combining the Pauli and SU(2) twirls never lowered accuracy by more than 0.6\,pp.

For the device-calibrated noise we select 16 qubits whose $T_1$, $T_2$, single-qubit and readout errors are closest to the device medians, and we use the median CZ error. The Kingston parameters are the calibration snapshot of 15 April 2026 distributed with the IBM Qiskit runtime, and the Garnet parameters are those distributed with the IQM Qiskit adapter. Each encoding qubit receives thermal relaxation for the duration of its gates, which are two single-qubit gates for the E1 direction qubit, one for the magnitude qubit, and five single-qubit gates and one CZ for an E2 pair, together with depolarizing errors per gate and its own asymmetric readout. This lumps the decoherence during the encoding at its end, which is accurate for encodings that last 0.1 to 0.3\,$\mu$s.

\subsection{Noise inside a trainable deep circuit}

To test Theorem~\ref{thm:main} beyond the perturbative regime we train an SU(2)-invariant re-uploading circuit~\cite{perezsalinas2020reuploading}. Per sensor it has 6 qubits, $L$ layers of data rotations and trainable exchange gates, and a linear head on the 15 invariants $\langle\bs_i\cdot\bs_j\rangle$. We train without noise and evaluate by density-matrix simulation with $T_1/T_2$ decoherence on every qubit in every time step, two-qubit depolarizing errors and readout errors, with the levels of Table~\ref{tab:levels}. The Pauli twirl is applied only where hardware allows it, not during the non-Clifford data rotations. Under dephasing-dominated noise the SU(2) twirl recovers 11 to 15\,pp that the Pauli twirl cannot, at $L=1$, 4 and 8, and at $L=1$ and 4 the advantage survives at equal shot budget. Under readout-dominated noise the two methods tie. Under noise calibrated to IQM Garnet and scaled by four, the SU(2) twirl stays within 2.2\,pp of the noiseless accuracy at all depths, while the Pauli twirl reaches only 0.656, 0.635 and 0.404, as Tables~\ref{tab:deep} and~\ref{tab:deepdev} show. Under strong noise deep circuits are shot-starved, and at $L=8$ every method in Table~\ref{tab:deep} stays between 0.18 and 0.25 even with $10^4$ shots, against a chance level of 0.077. Without mitigation the $L=8$ model under poor noise reaches 0.731 on unrotated data but only 0.331 under rotation, because it learns the orientation leaked by the noise.

The density-matrix simulation decomposes gates into native gates with virtual $R_z$. Every time step applies $T_1/T_2$ idle channels to every qubit for its duration, two-qubit gates carry depolarizing errors, and readout is a classical confusion matrix. The fair Pauli twirl replaces idle and depolarizing channels by their Pauli twirls in two-qubit, exchange and Clifford single-qubit steps and symmetrises the readout, and leaves the noise during the two non-Clifford data-rotation steps of each layer untouched. This restriction changes accuracy by at most 0.3\,pp relative to an idealised Pauli twirl. The SU(2) twirl averages 32 Haar rotations of the input, or uses one rotation per shot in the finite-shot runs, with 3 sampling seeds. The training set has 1500 windows and the test set 800. All simulation and analysis code was written with the assistance of an AI tool and checked by the authors, as stated in the Acknowledgments. For the device-calibrated runs we use the six qubits closest to the medians.

\begin{table}[t]
\caption{Noise levels for the re-uploading circuit. Gate times are 40\,ns for one-qubit and 100\,ns for two-qubit gates, and an exchange gate counts as three two-qubit gates. Readout is given as $P(1|0)/P(0|1)$. The columns 1q dep.\ and 2q dep.\ give the depolarizing error probabilities of one- and two-qubit gates.}\label{tab:levels}
\centering
\begin{tabular}{lccccc}
\toprule
Level & $T_1$ [$\mu$s] & $T_2$ [$\mu$s] & 1q dep. & 2q dep. & readout\\\midrule
typical & 100 & 80 & $5\times10^{-4}$ & 0.8\% & 1\%/3\%\\
poor & 30 & 20 & $10^{-3}$ & 2\% & 2\%/5\%\\
dephasing & $\infty$ & 8 & $10^{-3}$ & 2\% & 3.5\%/3.5\%\\
\bottomrule
\end{tabular}
\end{table}

\begin{table}[t]
\caption{Trainable $L$-layer re-uploading circuit with noise at every time step. Haar-rotation accuracy on fold 0 with 800 test windows and a standard error of about 1.6\,pp. The SU(2) twirl uses 32 rotations. The noiseless accuracies are 0.757, 0.676 and 0.669 for $L=1$, 4 and 8. The last column uses $10^4$ shots per basis.}\label{tab:deep}
\centering
\begin{tabular}{llcccc}
\toprule
$L$ & Noise & None & Pauli & SU(2) & SU(2), $10^4$ shots\\\midrule
1 & typical & 0.721 & 0.754 & 0.750 & 0.714, Pauli 0.728\\
1 & poor & 0.590 & 0.735 & 0.751 & 0.706, Pauli 0.703\\
1 & dephasing & 0.627 & 0.627 & \textbf{0.762} & \textbf{0.695}, Pauli 0.604\\
4 & poor & 0.676 & 0.700 & 0.698 & 0.597, Pauli 0.596\\
4 & dephasing & 0.604 & 0.605 & \textbf{0.719} & \textbf{0.561}, Pauli 0.522\\
8 & poor & 0.331 & 0.665 & 0.626 & 0.202, Pauli 0.233\\
8 & dephasing & 0.511 & 0.509 & \textbf{0.659} & 0.215, Pauli 0.185\\
\bottomrule
\end{tabular}
\end{table}

\begin{table}[t]
\caption{The trainable circuit of Table~\ref{tab:deep} under device-calibrated noise. Haar-rotation accuracy on fold 0 with a standard error of about 1.6\,pp. The left block uses exact expectations and the right block $10^4$ shots per basis.}\label{tab:deepdev}
\centering
\begin{tabular}{llcccccc}
\toprule
 & & \multicolumn{3}{c}{Exact} & \multicolumn{3}{c}{$10^4$ shots}\\ \cmidrule(lr){3-5}\cmidrule(lr){6-8}
Noise & $L$ & None & Pauli & SU(2) & None & Pauli & SU(2)\\\midrule
Kingston $\times1$ & 1 & 0.748 & 0.756 & 0.755 & 0.733 & 0.726 & 0.736\\
 & 4 & 0.676 & 0.672 & 0.672 & 0.678 & 0.675 & 0.684\\
 & 8 & 0.672 & 0.671 & 0.670 & 0.675 & 0.669 & 0.670\\
Kingston $\times4$ & 1 & 0.711 & 0.752 & 0.754 & 0.708 & 0.719 & 0.712\\
 & 4 & 0.685 & 0.676 & 0.672 & 0.671 & 0.679 & 0.672\\
 & 8 & 0.669 & 0.680 & 0.675 & 0.585 & 0.593 & 0.596\\
Garnet $\times1$ & 1 & 0.736 & 0.735 & \textbf{0.757} & 0.709 & 0.714 & 0.717\\
 & 4 & 0.695 & 0.686 & 0.677 & 0.689 & 0.676 & 0.693\\
 & 8 & 0.666 & 0.670 & 0.670 & 0.642 & 0.615 & 0.625\\
Garnet $\times4$ & 1 & 0.639 & 0.656 & \textbf{0.757} & 0.621 & 0.603 & \textbf{0.653}\\
 & 4 & 0.583 & 0.635 & \textbf{0.698} & 0.331 & 0.376 & 0.362\\
 & 8 & 0.131 & 0.404 & \textbf{0.647} & 0.165 & 0.154 & \textbf{0.239}\\
\bottomrule
\end{tabular}
\end{table}

\FloatBarrier
\providecommand{\newblock}{}

\end{document}